\documentclass[letterpaper,twocolumn,10pt]{article}
\usepackage{usenix-2020-09}
\usepackage{booktabs}
\usepackage{array}
\usepackage{pgfplots}
\pgfplotsset{compat=1.17}
\usetikzlibrary{positioning,arrows.meta,calc}
\usepackage{xcolor}
\definecolor{kev}{HTML}{9E342E}
\definecolor{pz}{HTML}{555D60}
\definecolor{res}{HTML}{214B73}
\hypersetup{linkcolor=res,citecolor=res,urlcolor=res}
\newcommand{\finding}[2]{%
  \par\smallskip\noindent
  \begin{tikzpicture}
    \node[fill=res!5,inner sep=6pt,text width=\dimexpr\linewidth-13pt\relax,
          align=left] (note) {\textcolor{res}{\textbf{Finding #1.}} #2};
    \draw[res,line width=1.4pt] (note.north west) -- (note.south west);
  \end{tikzpicture}\par\smallskip}
\usepackage{url}
\usepackage{amsmath}

\newcommand{\kevVersion}{2026.12.08}
\newcommand{\kevEntries}{1,815}
\newcommand{\kevUnassigned}{244}
\newcommand{\pzEntries}{413}
\newcommand{\topFourPapers}{6,098}

\newcommand{\kevShareEdge}{17.2\%}
\newcommand{\pzShareEdge}{2.0\%}

\newcommand{\kevShareIot}{6.9\%}
\newcommand{\pzShareIot}{0.0\%}

\newcommand{\kevShareBrowser}{10.0\%}
\newcommand{\pzShareBrowser}{31.0\%}

\newcommand{\kevShareOs}{21.1\%}
\newcommand{\pzShareOs}{27.8\%}

\newcommand{\kevShareMobile}{5.7\%}
\newcommand{\pzShareMobile}{21.0\%}

\newcommand{\kevShareClient}{9.9\%}
\newcommand{\pzShareClient}{13.0\%}

\newcommand{\kevShareEnterprise}{28.6\%}
\newcommand{\pzShareEnterprise}{5.2\%}

\newcommand{\kevShareIcs}{0.6\%}
\newcommand{\pzShareIcs}{0.0\%}

\newcommand{\kevEdgeYearMin}{8.2\%}
\newcommand{\kevEdgeYearMax}{21.7\%}
\newcommand{\plotKevEdge}{(2019,13.27) (2020,20.16) (2021,8.21) (2022,11.76) (2023,21.23) (2024,21.71) (2025,18.35)}

\newcommand{\acadCves}{1,797}
\newcommand{\acadInKev}{3}

\newcommand{\oeYear}{0.29}
\newcommand{\oeYearLow}{0.06}
\newcommand{\oeYearHigh}{0.84}

\newcommand{\nYear}{1,516}
\newcommand{\oePartYear}{0.27}
\newcommand{\oePartYearLow}{0.06}
\newcommand{\oePartYearHigh}{0.78}

\newcommand{\nPartYear}{1,516}
\newcommand{\oeVendor}{0.46}
\newcommand{\oeVendorLow}{0.09}
\newcommand{\oeVendorHigh}{1.34}

\newcommand{\nVendor}{1,338}
\newcommand{\oeVendorYear}{0.41}
\newcommand{\oeVendorYearLow}{0.08}
\newcommand{\oeVendorYearHigh}{1.18}

\newcommand{\nVendorYear}{1,168}
\newcommand{\oeVendorProduct}{0.55}
\newcommand{\oeVendorProductLow}{0.11}
\newcommand{\oeVendorProductHigh}{1.61}

\newcommand{\nVendorProduct}{1,188}
\newcommand{\csYear}{0.42}
\newcommand{\csYearLow}{0.09}
\newcommand{\csYearHigh}{1.24}

\newcommand{\csPartYear}{0.38}
\newcommand{\csPartYearLow}{0.08}
\newcommand{\csPartYearHigh}{1.11}

\newcommand{\csVendor}{0.52}
\newcommand{\csVendorLow}{0.11}
\newcommand{\csVendorHigh}{1.51}

\newcommand{\csVendorYear}{0.43}
\newcommand{\csVendorYearLow}{0.09}
\newcommand{\csVendorYearHigh}{1.24}

\newcommand{\csVendorProduct}{0.75}
\newcommand{\csVendorProductLow}{0.15}
\newcommand{\csVendorProductHigh}{2.19}

\newcommand{\csN}{1,038}

\newcommand{\ctlMatchVendorYear}{1,168}
\newcommand{\ctlMatchVendorProduct}{1,188}
\newcommand{\ctlMatchAll}{1,516}
\newcommand{\ctlObserved}{3}
\newcommand{\ctlInFeeds}{1,516}
\newcommand{\ctlNeverPublished}{281}
\newcommand{\ctlNvdTotal}{272,961}
\newcommand{\kevEdgeOfAll}{14.9\%}

\newcommand{\rqVendors}{1,189}
\newcommand{\rqResearch}{1,072}
\newcommand{\irrSrc}{1.67}
\newcommand{\irrSrcLow}{1.33}
\newcommand{\irrSrcHigh}{2.09}
\newcommand{\irrHw}{1.25}
\newcommand{\irrHwLow}{1.01}
\newcommand{\irrHwHigh}{1.53}
\newcommand{\irrKev}{0.88}
\newcommand{\irrKevLow}{0.67}
\newcommand{\irrKevHigh}{1.16}
\newcommand{\irrKevBig}{0.63}
\newcommand{\irrKevBigLow}{0.41}
\newcommand{\irrKevBigHigh}{0.97}
\newcommand{\irrSrcBigP}{0.07}

\newcommand{\mapOverallRate}{5.7}

\newcommand{\mapZeroKev}{57}
\newcommand{\mapPanelAKev}{599}
\newcommand{\mapPanelACves}{32,059}
\newcommand{\mapPanelBCves}{1,188}
\newcommand{\mapPanelAResearch}{115}
\newcommand{\mapPanelBResearch}{110}
\newcommand{\mapPanelASource}{1.3\%}
\newcommand{\mapPanelBSource}{37\%}

\newcommand{\lblPapers}{6,098}
\newcommand{\lblSurfacePapers}{1,975}
\newcommand{\lblInvalid}{2}
\newcommand{\lblJsdKev}{0.13}
\newcommand{\lblJsdPz}{0.23}
\newcommand{\lblJsdKevLow}{0.12}
\newcommand{\lblJsdKevHigh}{0.14}
\newcommand{\lblJsdPzLow}{0.21}
\newcommand{\lblJsdPzHigh}{0.24}
\newcommand{\lblJsdKevPz}{0.23}

\newcommand{\lblFloorKev}{0.002}
\newcommand{\lblFloorPz}{0.005}
\newcommand{\plotFloorKev}{0.0016}

\newcommand{\lblKappa}{0.42}
\newcommand{\lblRawAgree}{77.1\%}
\newcommand{\lblDisagree}{1,399}
\newcommand{\lblDisagreeSilent}{1,313}

\newcommand{\lblShareEdge}{6.0\%}
\newcommand{\lblShareEdgeLow}{5.0\%}
\newcommand{\lblShareEdgeHigh}{7.1\%}
\newcommand{\lblRuleEdge}{4.1\%}
\newcommand{\lblShareIot}{25.0\%}
\newcommand{\lblShareIotLow}{23.1\%}
\newcommand{\lblShareIotHigh}{26.8\%}
\newcommand{\lblRuleIot}{22.7\%}
\newcommand{\lblShareBrowser}{13.0\%}
\newcommand{\lblShareBrowserLow}{11.6\%}
\newcommand{\lblShareBrowserHigh}{14.5\%}
\newcommand{\lblRuleBrowser}{12.3\%}
\newcommand{\lblShareOs}{17.1\%}
\newcommand{\lblShareOsLow}{15.3\%}
\newcommand{\lblShareOsHigh}{18.7\%}
\newcommand{\lblRuleOs}{20.3\%}
\newcommand{\lblShareMobile}{17.2\%}
\newcommand{\lblShareMobileLow}{15.7\%}
\newcommand{\lblShareMobileHigh}{18.9\%}
\newcommand{\lblRuleMobile}{27.9\%}
\newcommand{\lblShareClient}{3.8\%}
\newcommand{\lblShareClientLow}{3.0\%}
\newcommand{\lblShareClientHigh}{4.7\%}
\newcommand{\lblRuleClient}{1.3\%}
\newcommand{\lblShareEnterprise}{13.2\%}
\newcommand{\lblShareEnterpriseLow}{11.7\%}
\newcommand{\lblShareEnterpriseHigh}{14.7\%}
\newcommand{\lblRuleEnterprise}{7.7\%}
\newcommand{\lblShareIcs}{4.7\%}
\newcommand{\lblShareIcsLow}{3.8\%}
\newcommand{\lblShareIcsHigh}{5.7\%}
\newcommand{\lblRuleIcs}{3.6\%}
\newcommand{\lblVenueEdgeMin}{5.0\%}
\newcommand{\lblVenueEdgeMax}{8.2\%}
\newcommand{\lblVenueEnterpriseMin}{10.3\%}
\newcommand{\lblVenueEnterpriseMax}{15.8\%}
\newcommand{\lblVenueJsdMin}{0.12}
\newcommand{\lblVenueJsdMax}{0.13}
\newcommand{\lblEdgeYearMin}{3.6\%}
\newcommand{\lblEdgeYearMax}{8.5\%}

\newcommand{\plotLblEdgeCi}{(2019,3.64) += (0,3.03) -= (0,2.42) (2020,8.47) += (0,4.52) -= (0,3.39) (2021,6.25) += (0,2.92) -= (0,2.92) (2022,6.64) += (0,3.12) -= (0,3.12) (2023,4.55) += (0,2.12) -= (0,2.12) (2024,6.52) += (0,2.80) -= (0,2.48) (2025,7.12) += (0,2.97) -= (0,2.67)}

\newcommand{\biasDminTwo}{0.065}
\newcommand{\biasDminThree}{0.037}
\newcommand{\biasDminFive}{0.013}

\newcommand{\biasBreakEdge}{3.2}
\newcommand{\biasBreakEnterprise}{2.6}
\newcommand{\biasBreakClient}{2.8}

\newcommand{\cohortKevEntries}{997}

\newcommand{\cohortKevEdge}{16.2\%}
\newcommand{\cohortPzEntries}{280}

\newcommand{\cohortBothKevJsd}{0.11}
\newcommand{\cohortBothPzJsd}{0.22}
\newcommand{\cohortResPapers}{1,827}
\newcommand{\cohortResEdge}{6.2\%}
\newcommand{\misMissedEdge}{267}

\newcommand{\repPapers}{2,542}
\newcommand{\repSurface}{865}
\newcommand{\repShareEdge}{6.4\%}
\newcommand{\repShareEnterprise}{10.9\%}

\newcommand{\repShareEdgeLow}{4.8\%}
\newcommand{\repShareEdgeHigh}{8.1\%}
\newcommand{\repJsdKev}{0.18}

\newcommand{\repJsdKevLow}{0.16}
\newcommand{\repJsdKevHigh}{0.21}
\newcommand{\repJsdTopFour}{0.018}
\newcommand{\certGap}{$1\times10^{-8}$}
\newcommand{\certGammaStar}{11.6}
\newcommand{\gammaExactKev}{21.1}
\newcommand{\pzLimit}{0.167}
\newcommand{\pzUnseenSurfaces}{2}
\newcommand{\pzUnseenResearch}{29.7\%}
\newcommand{\jointKevReclOne}{643}
\newcommand{\jointKevOmitOne}{none}
\newcommand{\jointEdgeReclOne}{221}
\newcommand{\jointEdgeOmitOne}{267}

\newcommand{\jointKevReclTwo}{408}
\newcommand{\jointKevOmitTwo}{1,950}
\newcommand{\jointEdgeReclTwo}{67}
\newcommand{\jointEdgeOmitTwo}{74}
\newcommand{\jointKevReclThree}{274}
\newcommand{\jointKevOmitThree}{1,148}
\newcommand{\jointEdgeReclThree}{9}
\newcommand{\jointEdgeOmitThree}{10}
\newcommand{\jointKevReclFive}{101}
\newcommand{\jointKevOmitFive}{472}
\newcommand{\jointEdgeReclFive}{0}
\newcommand{\jointEdgeOmitFive}{0}
\newcommand{\jointKevReclTen}{8}
\newcommand{\jointKevOmitTen}{32}
\newcommand{\jointEdgeReclTen}{0}
\newcommand{\jointEdgeOmitTen}{0}
\newcommand{\jointPzReclOne}{726}

\newcommand{\jointPzReclTwo}{584}

\newcommand{\jointPzReclThree}{567}

\newcommand{\jointPzReclFive}{567}

\newcommand{\jointPzReclTen}{567}

\newcommand{\jointOutside}{4,121}

\newcommand{\contrastConf}{1.89}
\newcommand{\contrastConfLow}{1.34}
\newcommand{\contrastConfHigh}{2.66}
\newcommand{\contrastConfP}{<0.001}
\newcommand{\contrastB}{1.65}
\newcommand{\contrastBLow}{1.10}
\newcommand{\contrastBHigh}{2.48}

\newcommand{\commonASrc}{1.49}
\newcommand{\commonASrcLow}{1.14}
\newcommand{\commonASrcHigh}{1.95}

\newcommand{\jointCells}{17}
\newcommand{\jointExactCells}{17}
\newcommand{\certPrimal}{$3\times10^{-9}$}
\newcommand{\taxFourKev}{0.10}
\newcommand{\taxFourPz}{0.21}
\newcommand{\taxTwoKev}{0.040}
\newcommand{\taxTwoPz}{0.040}
\newcommand{\taxEntRes}{19.2\%}
\newcommand{\taxEntKev}{45.8\%}
\newcommand{\caseKev}{145}
\newcommand{\caseRansom}{55}
\newcommand{\casePapersTopFour}{2}
\newcommand{\casePapersRep}{0}
\newcommand{\caseRows}{Ivanti & 39 & 12 & 0 & 0 \\ Citrix & 27 & 7 & 0 & 0 \\ Fortinet & 32 & 14 & 1 & 0 \\ SonicWall & 20 & 13 & 0 & 0 \\ Palo Alto Networks & 16 & 6 & 1 & 0 \\ Cisco ASA/Firepower & 11 & 3 & 0 & 0 \\}
\newcommand{\recKevYearMin}{2002}
\newcommand{\recKevYearMax}{2026}

\newcommand{\recKevSurface}{1,571}
\newcommand{\recPzYearMin}{2014}
\newcommand{\recPzYearMax}{2026}

\newcommand{\recPzSurface}{400}
\newcommand{\plotDminKev}{(1,0.1279) (1.5,0.0888) (2,0.0652) (3,0.0368) (5,0.0129) (10,0.0025) (20,0.0000) (50,0.0000)}
\newcommand{\plotDminPz}{(1,0.2260) (1.5,0.2064) (2,0.1950) (3,0.1812) (5,0.1703) (10,0.1671) (20,0.1671) (50,0.1671)}

\newcommand{\revASrc}{1.57}
\newcommand{\revASrcLow}{1.253}
\newcommand{\revASrcHigh}{1.97}

\newcommand{\revBVendors}{795}
\newcommand{\revBSrc}{1.29}
\newcommand{\revBSrcLow}{0.995}
\newcommand{\revBSrcHigh}{1.68}

\newcommand{\revBSrcP}{0.054}

\newcommand{\shaCorpus}{768422db5aef}
\newcommand{\shaKev}{9d3982cc8fc0}
\newcommand{\shaProjectZero}{5face7a3860b}
\newcommand{\shaResearchCves}{be12fb5cc102}
\newcommand{\shaCodebook}{ae609105ca54}
\newcommand{\shaLabelsQwen}{f63d30b2ae50}
\newcommand{\shaLabelsMistral}{8bd7dd05274b}
\newcommand{\nvdFeeds}{23}

\newcommand{\plotTeaserKev}{(0.64,0) (5.67,1) (6.94,2) (9.93,3) (9.99,4) (17.19,5) (21.07,6) (28.58,7)}
\newcommand{\plotTeaserPz}{(0.00,0) (21.00,1) (0.00,2) (13.00,3) (31.00,4) (2.00,5) (27.75,6) (5.25,7)}

\newcommand{\plotTeaserResearchCi}{(4.70886,0) += (1.01106,0) -= (0.93243,0) (17.21519,1) += (1.70239,0) -= (1.54393,0) (24.96203,2) += (1.86601,0) -= (1.88119,0) (3.79747,3) += (0.86419,0) -= (0.81161,0) (13.01266,4) += (1.45015,0) -= (1.43693,0) (6.02532,5) += (1.07739,0) -= (1.01027,0) (17.06329,6) += (1.63258,0) -= (1.72495,0) (13.21519,7) += (1.51310,0) -= (1.54437,0)}

\newcommand{\plotTeaserResearchAltCi}{(2.47604,0) += (0.67891,0) -= (0.55911,0) (13.49840,1) += (1.39776,0) -= (1.31789,0) (16.65335,2) += (1.55751,0) -= (1.39776,0) (6.62939,3) += (0.99840,0) -= (0.95847,0) (10.70288,4) += (1.23802,0) -= (1.19808,0) (6.46965,5) += (0.99840,0) -= (0.95847,0) (17.73163,6) += (1.51757,0) -= (1.47764,0) (25.83866,7) += (1.75719,0) -= (1.71725,0)}

\newcommand{\teaserBudget}{103}

\newcommand{\teaserRelabelEnterpriseFacing}{207}

\newcommand{\teaserMistralIcs}{2.5\% (1.9\%--3.2\%)}

\newcommand{\teaserMistralMobile}{13.5\% (12.2\%--14.9\%)}

\newcommand{\teaserMistralIot}{16.7\% (15.3\%--18.2\%)}

\newcommand{\teaserMistralClient}{6.6\% (5.7\%--7.6\%)}

\newcommand{\teaserMistralBrowser}{10.7\% (9.5\%--11.9\%)}

\newcommand{\teaserMistralEdge}{6.5\% (5.5\%--7.5\%)}
\newcommand{\teaserRelabelEdge}{67}
\newcommand{\teaserMistralOs}{17.7\% (16.3\%--19.2\%)}

\newcommand{\teaserMistralEnterprise}{25.8\% (24.1\%--27.6\%)}
\newcommand{\teaserRelabelEnterprise}{69}

\newcommand{\gfiveVendors}{1,189}
\newcommand{\gfiveSpearman}{0.19}
\newcommand{\gfiveIrr}{1.67}
\newcommand{\gfiveIrrLow}{1.37}
\newcommand{\gfiveIrrHigh}{2.04}

\newcommand{\gfiveEdgeMaxDebian}{4.1\%}

\newcommand{\filterLabelled}{6,501}
\newcommand{\filterExcluded}{403}

\newcommand{\filterUnfilteredJsdKev}{0.13}
\newcommand{\filterUnfilteredJsdPz}{0.23}

\newcommand{\corpusAbstractCoverage}{94\%}

\newcommand{\cohortAddedYears}{2021--2025}
\newcommand{\cohortAddedKevEntries}{1,320}
\newcommand{\cohortAddedKevJsd}{0.12}
\newcommand{\cohortAddedKevEdge}{15.8\%}
\newcommand{\cohortAddedResEdge}{6.2\%}
\newcommand{\cohortAddedKevJsdMin}{0.11}
\newcommand{\cohortAddedKevJsdMax}{0.15}

\newcommand{\cohortAddedPzDated}{133}
\newcommand{\cohortAddedPzRows}{413}
\newcommand{\plotCohortAddedKevEdge}{(2021,13.14) (2022,14.14) (2023,17.26) (2024,20.00) (2025,18.96)}

\newcommand{\gfourPapers}{6,098}
\newcommand{\gfourKappa}{0.68}
\newcommand{\gfourRawAgree}{81.7\%}

\newcommand{\gfourKappaSurfaceMin}{0.46}
\newcommand{\gfourKappaSurfaceMax}{0.84}

\newcommand{\gfourBudget}{163}

\newcommand{\instDisagreements}{1,116}
\newcommand{\instLargestCell}{363}

\newcommand{\instSecondCell}{115}

\newcommand{\instQwenJsdKev}{0.13}
\newcommand{\instQwenJsdLowKev}{0.12}
\newcommand{\instQwenJsdHighKev}{0.14}
\newcommand{\instQwenFloorKev}{0.0016}
\newcommand{\instQwenGammaStarKev}{11.6}
\newcommand{\instQwenGammaExactKev}{21.1}
\newcommand{\instQwenReclTwoKev}{408}

\newcommand{\instQwenEdgeClosesKev}{3.2}

\newcommand{\instQwenJsdPz}{0.23}

\newcommand{\instQwenShareEdge}{6.0\%}

\newcommand{\instQwenJsdKevSeven}{0.13}

\newcommand{\instQwenGammaStarKevSeven}{11.3}

\newcommand{\instQwenReclTwoKevSeven}{328}

\newcommand{\instMistralJsdKev}{0.05}
\newcommand{\instMistralJsdLowKev}{0.05}
\newcommand{\instMistralJsdHighKev}{0.06}

\newcommand{\instMistralGammaStarKev}{4.9}
\newcommand{\instMistralGammaExactKev}{10.3}
\newcommand{\instMistralReclTwoKev}{172}

\newcommand{\instMistralDminTwoKev}{0.020}

\newcommand{\instMistralEdgeClosesKev}{3.0}

\newcommand{\instMistralJsdPz}{0.22}

\newcommand{\instMistralShareEdge}{6.5\%}

\newcommand{\instMistralJsdKevSeven}{0.07}

\newcommand{\instMistralGammaStarKevSeven}{5.0}

\newcommand{\instMistralReclTwoKevSeven}{174}

\newcommand{\instRuleJsdKev}{0.20}
\newcommand{\instRuleJsdLowKev}{0.18}
\newcommand{\instRuleJsdHighKev}{0.23}

\newcommand{\instRuleGammaStarKev}{19.4}
\newcommand{\instRuleGammaExactKev}{45.1}
\newcommand{\instRuleReclTwoKev}{206}

\newcommand{\instRuleEdgeClosesKev}{4.9}

\newcommand{\instRuleJsdPz}{0.21}

\newcommand{\instRuleShareEdge}{4.1\%}

\newcommand{\instRuleJsdKevSeven}{0.18}

\newcommand{\instRuleGammaStarKevSeven}{18.6}

\newcommand{\instRuleReclTwoKevSeven}{154}

\newcommand{\jointMKevReclTwo}{172}

\newcommand{\precKevReassigned}{25}

\newcommand{\precKevEdgeReg}{17.2\%}

\newcommand{\precKevEdgeEntFirst}{16.9\%}

\newcommand{\noVendorKevShare}{10.8\%}
\newcommand{\noVendorPzEdge}{8}
\newcommand{\noVendorPzAssigned}{400}
\newcommand{\noVendorPzShare}{2.0\%}

\newcommand{\mentionsSrc}{1.39}
\newcommand{\mentionsKev}{0.99}
\newcommand{\mentionsContrast}{1.41}
\newcommand{\mentionsContrastLow}{0.86}
\newcommand{\mentionsContrastHigh}{2.31}
\newcommand{\mentionsSrcLow}{1.00}
\newcommand{\mentionsSrcHigh}{1.92}
\newcommand{\mentionsKevLow}{0.56}
\newcommand{\mentionsKevHigh}{1.73}
\newcommand{\mentionsFamily}{Poisson (HC1)}
\newcommand{\mentionsVendors}{1,189}

\newcommand{\mentionsDropContrast}{1.21}
\newcommand{\mentionsDropContrastLow}{0.83}
\newcommand{\mentionsDropContrastHigh}{1.78}

\newcommand{\explorCvssContrast}{1.72}
\newcommand{\explorCvssContrastLow}{1.21}
\newcommand{\explorCvssContrastHigh}{2.43}

\newcommand{\explorProductsContrast}{1.91}
\newcommand{\explorProductsContrastLow}{1.34}
\newcommand{\explorProductsContrastHigh}{2.71}

\newcommand{\explorCvssIrr}{1.46}
\newcommand{\explorCvssIrrLow}{1.10}
\newcommand{\explorCvssIrrHigh}{1.93}

\newcommand{\revTwoZinbContrast}{1.89}
\newcommand{\revTwoZinbContrastLow}{1.34}
\newcommand{\revTwoZinbContrastHigh}{2.66}

\newcommand{\revTwoZinbZeros}{1,037}
\newcommand{\revTwoZinbVendors}{1,189}
\newcommand{\revTwoTvQwenKev}{0.37}
\newcommand{\revTwoTvFloorKev}{0.038}
\newcommand{\revTwoHelQwenKev}{0.30}
\newcommand{\revTwoHelFloorKev}{0.034}

\newcommand{\gsixLabels}{200}

\newcommand{\gsixQwenAccNine}{87\%}

\newcommand{\gsixQwenKappaNine}{0.74}

\newcommand{\gsixQwenSurfErr}{33\%}
\newcommand{\gsixQwenCorrJsdKev}{0.08}
\newcommand{\gsixQwenCorrJsdKevLow}{0.06}
\newcommand{\gsixQwenCorrJsdKevHigh}{0.14}

\newcommand{\gsixQwenCorrGammaStar}{12.4}
\newcommand{\gsixQwenCorrShareEdge}{7.4\%}
\newcommand{\gsixQwenBudget}{659}
\newcommand{\gsixQwenMissingRange}{0.050--0.080}

\newcommand{\gsixMistralAccNine}{78\%}

\newcommand{\gsixMistralKappaNine}{0.63}

\newcommand{\gsixMistralSurfErr}{45\%}
\newcommand{\gsixMistralCorrJsdKev}{0.06}
\newcommand{\gsixMistralCorrJsdKevLow}{0.04}
\newcommand{\gsixMistralCorrJsdKevHigh}{0.15}

\newcommand{\gsixMistralCorrGammaStar}{8.6}
\newcommand{\gsixMistralCorrShareEdge}{10.2\%}
\newcommand{\gsixMistralBudget}{1,139}
\newcommand{\gsixMistralMissingRange}{0.047--0.067}

\newcommand{\gsixDCellQwen}{26}
\newcommand{\gsixDCellMistral}{6}
\newcommand{\gsixDCellNeither}{18}

\newcommand{\textAuditChecked}{2,052}
\newcommand{\textAuditPrefix}{889}
\newcommand{\textAuditBroad}{1,041}
\newcommand{\textAuditQwenChanged}{11}
\newcommand{\textAuditQwenRestricted}{0.134}
\newcommand{\textAuditQwenWithoutUsenix}{0.124}
\newcommand{\textAuditMistralChanged}{6}
\newcommand{\textAuditMistralRestricted}{0.055}
\newcommand{\textAuditMistralWithoutUsenix}{0.048}
\newcommand{\textAuditPairs}{125}
\newcommand{\textAuditMaxDelta}{0.0007}

\newcommand{\pzMissingQwen}{22.3\%}
\newcommand{\pzMissingMistral}{13.0\%}

\newcommand{\repMJsdKev}{0.08}

\newcommand{\repNoTruncJsdKev}{0.19}

\newcommand{\repMNoTruncJsdKev}{0.08}

\newcommand{\accessConsulted}{2026-12-09}
\newcommand{\accessFollowup}{2026-12-13}
\newcommand{\accessDirectKev}{68}
\newcommand{\accessDirectRansom}{33}
\newcommand{\accessBroadKev}{95}
\newcommand{\accessBroadRansom}{40}

\newcommand{\accessRows}{%
Fortinet$^{1\text{--}3}$ & yes, permanent capped evaluation & 1 vCPU, 2 GiB, weak crypto & prohibited & prohibited & upgrades need contract \\
\addlinespace[3pt]
Citrix$^{4\text{--}6}$ & yes, free Express or 90-day trial & 250 SSL sessions, 20 Mbps & prohibited & confidentiality terms & downloads need maintenance \\
\addlinespace[3pt]
Palo Alto Networks$^{7\text{--}9}$ & trial on request & 15 to 30 days & prohibited & prohibited & install needs support license \\
\addlinespace[3pt]
SonicWall$^{10\text{--}13}$ & trial with account & 15 to 90 days & restricted & prior written consent & tied to active contract \\
\addlinespace[3pt]
Cisco$^{14\text{--}17}$ & Modeling Labs Free & in-lab demo only & prohibited & not found & contract (forum reports only) \\
\addlinespace[3pt]
Ivanti$^{18\text{--}20}$ & no; sales-mediated trial & license server only & prohibited unless law permits & prior written consent & not found \\}
\newcommand{\accessSources}{%
{\footnotesize\raggedright
\noindent\begin{minipage}{\linewidth}\raggedright
\textbf{Fortinet}\par
\hangindent=1.6em [1]~\href{https://docs.fortinet.com/document/fortigate-private-cloud/7.2.0/kvm-administration-guide/504166/fortigate-vm-evaluation-license}{\nolinkurl{docs.fortinet.com/document/fortigate-private-cloud/7.2.0/kvm-administration-guide/504166/fortigate-vm-evaluation-license}}\par
\hangindent=1.6em [2]~\href{https://www.fortinet.com/content/dam/fortinet/assets/legal/EULA.pdf}{\nolinkurl{www.fortinet.com/content/dam/fortinet/assets/legal/EULA.pdf}}\par
\hangindent=1.6em [3]~\href{https://docs.fortinet.com/document/fortigate/7.6.4/administration-guide/320693}{\nolinkurl{docs.fortinet.com/document/fortigate/7.6.4/administration-guide/320693}}\par
\end{minipage}\par
\smallskip
\noindent\begin{minipage}{\linewidth}\raggedright
\textbf{Citrix (Cloud Software Group)}\par
\hangindent=1.6em [4]~\href{https://docs.netscaler.com/en-us/citrix-adc/current-release/licensing}{\nolinkurl{docs.netscaler.com/en-us/citrix-adc/current-release/licensing}}\par
\hangindent=1.6em [5]~\href{https://www.cloud.com/content/dam/cloud/documents/legal/end-user-agreement.pdf}{\nolinkurl{www.cloud.com/content/dam/cloud/documents/legal/end-user-agreement.pdf}}\par
\hangindent=1.6em [6]~\href{https://support.citrix.com/external/article/CTX241500/netscaler-adc-firmware-release-cycle.html}{\nolinkurl{support.citrix.com/external/article/CTX241500/netscaler-adc-firmware-release-cycle.html}}\par
\end{minipage}\par
\smallskip
\noindent\begin{minipage}{\linewidth}\raggedright
\textbf{Palo Alto Networks}\par
\hangindent=1.6em [7]~\href{https://www.paloaltonetworks.com/vm-series-trial}{\nolinkurl{www.paloaltonetworks.com/vm-series-trial}}\par
\hangindent=1.6em [8]~\href{https://www.paloaltonetworks.com/legal/eula}{\nolinkurl{www.paloaltonetworks.com/legal/eula}}\par
\hangindent=1.6em [9]~\href{https://docs.paloaltonetworks.com/pan-os/10-2/pan-os-web-interface-help/device/device-software}{\nolinkurl{docs.paloaltonetworks.com/pan-os/10-2/pan-os-web-interface-help/device/device-software}}\par
\end{minipage}\par
\smallskip
\noindent\begin{minipage}{\linewidth}\raggedright
\textbf{SonicWall}\par
\hangindent=1.6em [10]~\href{https://www.sonicwall.com/resources/trials-landing/sonicwall-nsv-next-gen-virtual-firewall-trial}{\nolinkurl{www.sonicwall.com/resources/trials-landing/sonicwall-nsv-next-gen-virtual-firewall-trial}}\par
\hangindent=1.6em [11]~\href{https://www.sonicwall.com/legal/end-user-product-agreements}{\nolinkurl{www.sonicwall.com/legal/end-user-product-agreements}}\par
\hangindent=1.6em [12]~\href{https://www.sonicwall.com/support/knowledge-base/180705140131923}{\nolinkurl{www.sonicwall.com/support/knowledge-base/180705140131923}}\par
\hangindent=1.6em [13]~\href{https://www.sonicwall.com/legal/end-user-product-agreements/end-user-license-agreement}{\nolinkurl{www.sonicwall.com/legal/end-user-product-agreements/end-user-license-agreement}}\par
\end{minipage}\par
\smallskip
\noindent\begin{minipage}{\linewidth}\raggedright
\textbf{Cisco}\par
\hangindent=1.6em [14]~\href{https://www.cisco.com/c/en/us/products/collateral/security/adaptive-security-virtual-appliance-asav/datasheet-c78-733399.html}{\nolinkurl{www.cisco.com/c/en/us/products/collateral/security/adaptive-security-virtual-appliance-asav/datasheet-c78-733399.html}}\par
\hangindent=1.6em [15]~\href{https://developer.cisco.com/docs/modeling-labs/asav}{\nolinkurl{developer.cisco.com/docs/modeling-labs/asav}}\par
\hangindent=1.6em [16]~\href{https://www.cisco.com/c/dam/en_us/about/doing_business/legal/Cisco_General_Terms.pdf}{\nolinkurl{www.cisco.com/c/dam/en_us/about/doing_business/legal/Cisco_General_Terms.pdf}}\par
\hangindent=1.6em [17]~\href{https://developer.cisco.com/docs/modeling-labs/cml-free/}{\nolinkurl{developer.cisco.com/docs/modeling-labs/cml-free/}}\par
\end{minipage}\par
\smallskip
\noindent\begin{minipage}{\linewidth}\raggedright
\textbf{Ivanti}\par
\hangindent=1.6em [18]~\href{https://help.ivanti.com/ps/help/en_US/ICS/22.x/depg-vm/ps_ics_ips_virtualapp_deploy/chp1_virtual_appliances.htm}{\nolinkurl{help.ivanti.com/ps/help/en_US/ICS/22.x/depg-vm/ps_ics_ips_virtualapp_deploy/chp1_virtual_appliances.htm}}\par
\hangindent=1.6em [19]~\href{https://ivanti.com/ty/security/trial/connect-secure-virtual-appliance}{\nolinkurl{ivanti.com/ty/security/trial/connect-secure-virtual-appliance}}\par
\hangindent=1.6em [20]~\href{https://www.ivanti.com/company/legal/eula}{\nolinkurl{www.ivanti.com/company/legal/eula}}\par
\end{minipage}\par}}

\begin{document}

\date{}
\title{\Large \bf Under the Streetlight: Comparing\\
Security Research Attention with Exploitation Records}
\author{Sidnei Barbieri, Ágney Lopes Roth Ferraz}
\hypersetup{pdfauthor={Sidnei Barbieri, Ágney Lopes Roth Ferraz},pdftitle={Under the Streetlight: Comparing Security Research Attention with Exploitation Records}}
\maketitle

\begin{abstract}
Switching exploitation records reverses the apparent gap between
research attention and observed exploitation for network edge appliances.
We classify the primary targets of \topFourPapers{} papers from
four security venues. Among papers assigned to eight attack surfaces,
edge appliances account for \lblShareEdge{} under Qwen and
\instMistralShareEdge{} under Mistral. Their share is \kevShareEdge{}
in the U.S. Cybersecurity and Infrastructure Security Agency's Known
Exploited Vulnerabilities catalog (KEV) and \pzShareEdge{} in Google
Project Zero's record of in-the-wild zero-days, using the same eight surfaces.

Matching the edge share alone can hide differences elsewhere.
One author labeled 120 randomly
sampled papers without seeing model outputs. After calibration,
both models' distributions still diverge from KEV by more than
the 95th percentile under KEV resampling. We ask how many original labels
must change if detection probabilities can vary twofold across
surfaces. For Qwen, \jointEdgeReclTwo{} changes suffice to align the
edge share. Reaching the resampling benchmark across all eight
surfaces takes at least \jointKevReclTwo{} changes for Qwen and
\jointMKevReclTwo{} for Mistral. Estimated disagreements exceed
both thresholds. Yet within those budgets, the category changes
observed in the sample cannot close the gap for either model,
even if repeated. Neither model assigned a sampled paper to
industrial control. Allowing unrestricted corrections to that
category in addition to the observed changes closes the gap.
A team choosing a testbed should therefore select a record that
represents its users and audit rare categories before attributing
the gap to research priorities.
\end{abstract}

\section{Introduction}

Suppose a research team can build one new testbed and is considering
network edge appliances such as firewalls and gateways. Does this
class of systems account for a smaller share of security papers than
of observed exploitation? Counting papers tells the team where
researchers have looked. The answer also depends on what defenders
record. For the same papers, two public records give opposite answers.

The choice of a testbed can shape which questions researchers pursue.
Sekar illustrates this streetlight effect with ACM SIGCOMM
papers from 1990 to 2025: datasets, simulators and metrics make some
networking problems easier to study~\cite{sekar2026streetlight}.
In security, public code and evaluation images play a similar role.
Exploitation records offer a way to compare the systems researchers
study with those defenders encounter. The challenge is to separate
differences in attention from differences in what each record captures.

The U.S. Cybersecurity and
Infrastructure Security Agency's (CISA) Known Exploited
Vulnerabilities (KEV) catalog lists vulnerabilities
with reliable evidence of exploitation, curated for federal enterprise
defenders~\cite{cisa2026kev}; Google Project Zero lists zero-days detected in the
wild (P0), collected by a browser and mobile vendor~\cite{projectzero2026itw}. Comparing
research with these records requires two measurement choices. A record's
eligibility and detection practices shape which systems it sees. The
classification rule determines which systems the literature appears to study.
Prior work maps publication topics and studies how papers use vulnerability
identifiers~\cite{baset2019reflection,demir2026fourdecades,schloegel2025cves}; exploit
prediction studies recorded exploitation without measuring research
attention~\cite{jacobs2021exploit,suciu2022expected} (\S\ref{sec:related}).

We compare the systems studied in \topFourPapers{} papers from four security
venues in 2019--2026 with those in KEV and Project Zero. We measure how
research attention differs from each record across eight attack surfaces
(\S\ref{sec:rq1}) and how much observation bias and classification error
could explain the differences (\S\ref{sec:bias}).

For vulnerabilities and vendors, we use KEV and a separate corpus of
Common Vulnerabilities and Exposures (CVE) identifiers claimed in
papers~\cite{schloegel2025cves}. Do these vulnerabilities appear in KEV
less often than comparable ones (\S\ref{sec:cve})? Across vendors, which
measure better distinguishes those with more research-claimed CVEs:
references to public code or the share of vulnerabilities in KEV
(\S\ref{sec:vendors})?

\begin{figure}[t]
\centering
\begin{tikzpicture}
\begin{axis}[scale only axis, width=0.702\columnwidth, height=5.25cm,
  xmin=-1.3, xmax=33, xtick={0,10,20,30}, axis lines*=left,
  ymin=-0.5, ymax=7.5, ytick={0,...,7}, ytick style={draw=none},
  yticklabels={Industrial control, Mobile, IoT / NAS firmware, Document clients,
    Browsers, Edge appliances, OS kernels, Enterprise servers},
  xlabel={Share within the eight surfaces (\%)}, xmajorgrids, grid style={black!13},
  tick label style={font=\footnotesize}, label style={font=\footnotesize},
  legend style={font=\footnotesize, at={(0.39,1.025)}, anchor=south, draw=none,
    legend columns=2, /tikz/every even column/.append style={column sep=6pt}},
  legend cell align=left]
\foreach \row in {0.5,2.5,4.5,6.5}{
  \edef\band{\noexpand\fill[black!4] (axis cs:-1.3,\row) rectangle
    (axis cs:33,\row+1);}\band
}
\addplot[only marks, mark=*, mark size=1.85pt, kev,
  y filter/.expression={y+0.36}] coordinates {\plotTeaserKev};
\addplot[only marks, mark=triangle*, mark size=2.25pt, pz,
  y filter/.expression={y+0.12}] coordinates {\plotTeaserPz};
\addplot[only marks, mark=square*, mark size=1.65pt, res,
  y filter/.expression={y-0.12},
  error bars/.cd, x dir=both, x explicit] coordinates {\plotTeaserResearchCi};
\addplot[only marks, mark=diamond, mark size=2pt, res, y filter/.expression={y-0.36},
  error bars/.cd, x dir=both, x explicit] coordinates {\plotTeaserResearchAltCi};
\legend{KEV, Project Zero, Papers (Qwen), Papers (Mistral)}
\end{axis}
\end{tikzpicture}
\caption{Shares within eight attack surfaces for the top-four papers and two
exploitation records. Research points show uncalibrated labels with 95\% bootstrap
intervals. Rows are ordered by KEV share. IoT: Internet of Things. NAS:
network-attached storage. OS: operating system.}
\label{fig:teaser}
\end{figure}
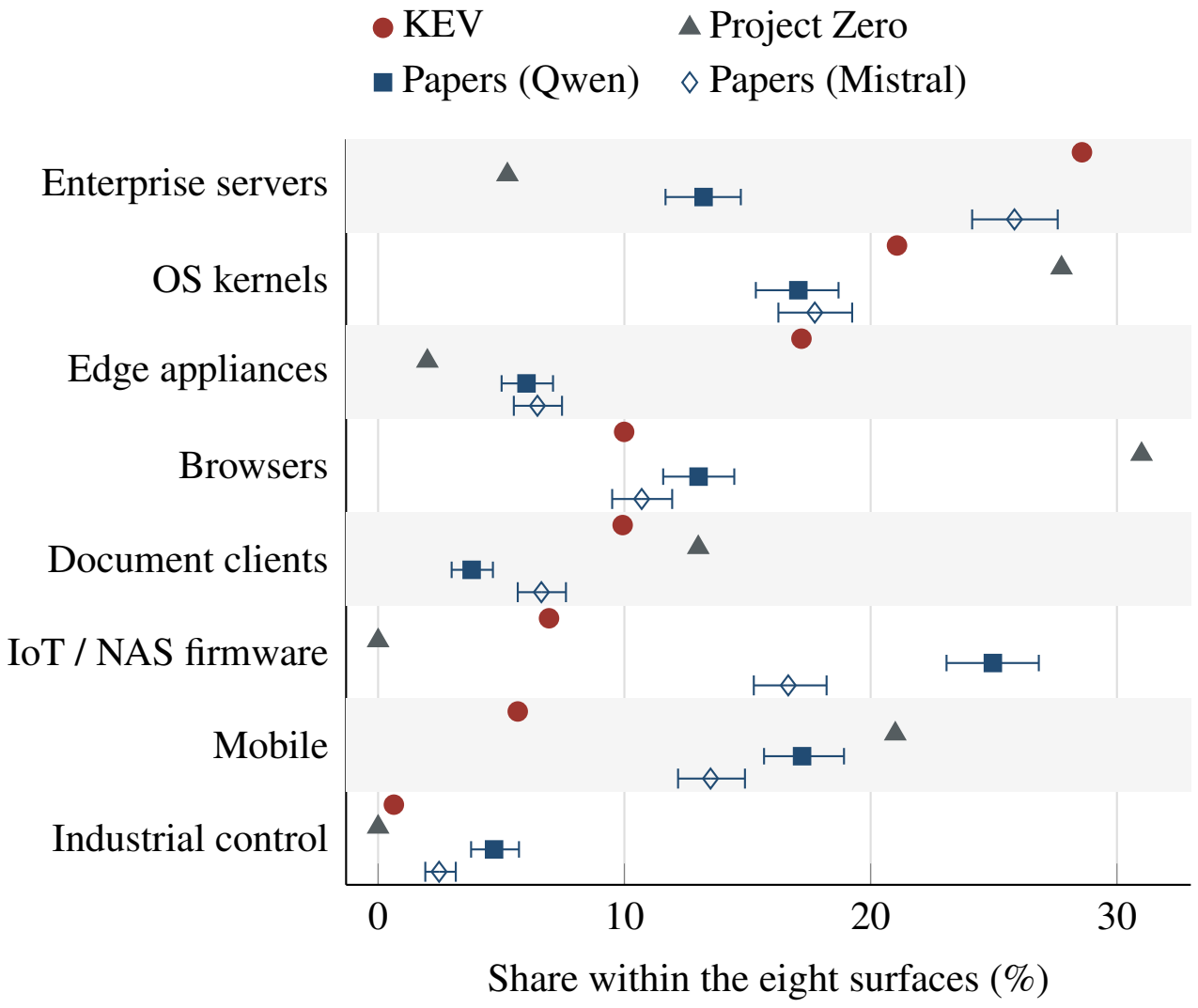

In Figure~\ref{fig:teaser}, edge appliances account for
\lblShareEdge{} of Qwen's surface papers
and \instMistralShareEdge{} of Mistral's. Both estimates are below
KEV (\kevShareEdge{}) and above Project Zero (\pzShareEdge{}).
Switching records reverses the gap under either classifier.
Across all eight surfaces, the
Jensen--Shannon divergence between the records (\lblJsdKevPz{} bits)
is as large, to two decimal places, as that between Qwen and
Project Zero (\lblJsdPz{} bits), and larger than that between Qwen
and KEV (\lblJsdKev{} bits).

Against KEV, the size of the divergence depends on the labeling instrument.
With the raw labels held fixed, reaching the KEV resampling reference requires
a detection-rate ratio of \instMistralGammaStarKev{} to \instRuleGammaStarKev{}
across instruments (Table~\ref{tab:instruments}). We labeled each paper
with Qwen, Mistral and a title-only rule. The author labeled 120 randomly
sampled papers and 80 selected model disagreements without seeing the
model outputs. We use only the random sample to calibrate the model
distributions. After calibration, divergence from KEV is \gsixQwenCorrJsdKev{}
bits for Qwen and \gsixMistralCorrJsdKev{} bits for Mistral; both intervals
lie above the record's resampling reference. Agreement with the author and
verbatim evidence capture different properties of a label: a model can quote the
abstract correctly and still mistake a supporting example for its target. The
author-based disagreement budgets are large enough to close the distributional
gap under twofold observation bias when label changes concentrate where they
have the greatest effect. The edge-appliance contrast illustrates why the
distinction matters: edges account for \kevShareEdge{} of KEV and
\instQwenShareEdge{} of research under Qwen, but that share alone can align at a
detection-rate ratio near \instQwenEdgeClosesKev{} even with labels fixed.

Research-claimed CVEs reach KEV at \oeYear{} times the rate of CVEs from the
same year, but only \ctlObserved{} are in KEV, and on the population every matching
scheme can compare, every confidence interval includes one.

In the registered vendor model, the estimated rate ratio for
research-claimed CVEs per standard
deviation is \irrSrc{} for the public-source proxy and \irrKev{} for KEV
share. A follow-up contrast gives their ratio as \contrastConf{} (95\% confidence interval
\contrastConfLow{}--\contrastConfHigh{}). A separate audit examines six
edge-appliance vendors with \caseKev{} KEV entries, \caseRansom{} of them used in
ransomware. Only \casePapersTopFour{} top-four papers name any of these vendors.
Neither studies their appliances. Of four vendors documenting evaluation
images without purchase, three explicitly restrict benchmark disclosure. The
surface-level divergence also appears in \repPapers{} papers from five other
venues, under both model families.

The same question runs through all three comparisons: how far
can the evidence move before the conclusion changes? For surface
shares, we compute joint bounds on observation bias and label error
and check the single-surface arithmetic in Lean~4 (\S\ref{sec:bias}).
For vulnerabilities, we hold the comparison population fixed across
matching schemes (\S\ref{sec:cve}). For vendors, we distinguish
references to public code from access to an affected release
(\S\ref{sec:vendors}--\S\ref{sec:implications}).

\section{Background and Related Work}
\label{sec:related}

Sekar grouped SIGCOMM titles by topic to trace changes in research
attention~\cite{sekar2026streetlight}. Security researchers have
reconstructed similar publication histories.
Baset and Denning traced topics and authorship at four venues through
2015~\cite{baset2019reflection}; Demir et al.\ analyzed more than 13,000 papers
from 1980 to 2023~\cite{demir2026fourdecades}. Walter et al.\ compare
9,728 conference talks across academia and industry, mapping abstracts to
security frameworks and checking agreement across classification
methods~\cite{walter2026shares}. Both sides of that comparison measure
what communities present; neither counts exploited vulnerabilities.

Schloegel et al.\ showed that counts of CVEs claimed in papers are
a poor proxy for impact~\cite{schloegel2025cves}. We use their released
identifiers to match vulnerabilities. Our separate analysis of paper
targets also includes studies that claim no CVE.
Liu et al.~\cite{liu2025industrial} compare which aspects of a
vulnerability, such as remediation, appear in industry advisories and
academic papers. Their unit of comparison is the information reported
about a vulnerability.
Mell et al.~\cite{mell2024weaknesses} estimate how often different
weakness classes are exploited. A weakness class describes what failed;
a surface describes where the flaw is exposed. Measuring one does not
establish how research attention is distributed across the other.

The Exploit Prediction Scoring System (EPSS)~\cite{jacobs2021exploit}, Expected
Exploitability~\cite{suciu2022expected} and case-control studies of severity scores
and exploits~\cite{allodi2014casecontrol} estimate which vulnerabilities attackers will
use; earlier work predicted exploits from vulnerability
descriptions~\cite{bozorgi2010beyond} and social media~\cite{sabottke2015vulnerability}.
Field studies document selective exploitation and delays before disclosure
or public exploit release~\cite{nayak2014some,bilge2012before,householder2020exploit},
alongside markets for exploits~\cite{allodi2017economic} and patch
deployment~\cite{durumeric2014matter,nappa2015attack,li2017large}.
These studies inform CVE-level patch prioritization. Our comparison
instead asks how large the differences in coverage across surfaces
would need to be to explain the observed distributional gap.

Studies of evaluation practice in security~\cite{herley2017sok}
document pitfalls in machine learning~\cite{arp2022dos},
fuzzing~\cite{klees2018evaluating,schloegel2024prudent},
malware experiments~\cite{rossow2012prudent} and
classification~\cite{pendlebury2019tesseract}, intrusion
detection~\cite{sommer2010outside}, systems benchmarks~\cite{kouwe2019benchmarking},
and reproducibility~\cite{olszewski2023get,mu2018understanding,collberg2016repeatability}.
Klemmer et al.\ audit reporting transparency in 200 usable privacy and
security papers~\cite{klemmer2025how}. Work on networking examines
dataset reuse~\cite{ram2026wireless} and synthetic substitutes~\cite{chen2026synthetic}.
For edge appliances, we examine what vendors document about access
to evaluation images and permission to publish benchmarks.

Apruzzese et al.\ compare adversarial learning research with
actual tactics~\cite{apruzzese2023real}. Surveying 271 practitioners,
Grosse et al.\ find that threat models often assume access to
information attackers rarely have~\cite{grosse2024more}. We compare
systems: titles and abstracts identify the systems studied, and
exploitation records identify those affected.

Furumoto et al.~\cite{furumoto2026intelligence} identify vendor
coverage as a source of variation in threat intelligence evaluations.
Our vendor analysis holds the comparison population fixed and
changes the measure of public code availability.
Khoury et al.~\cite{khoury2025mining} combined four sources to identify
4,008 exploited vulnerabilities, of which 3,471 appeared in just
one source. Pooling expands coverage but hides how the choice of
record affects the comparison. We keep KEV and Project Zero separate
to test whether the same research gap appears against both.

Oppenheimer traces how incident discovery and
public reporting select which attacks enter a dataset~\cite{oppenheimer2024discovery};
Vi\'ci\'c et al.\ apply a selection model to cyber incident
data~\cite{vicic2026missingness}. Our analysis asks which comparisons
survive stated bounds on differential observation, following
the logic of partial identification~\cite{manski2003partial}.
Maia Polo et al.\ use related reasoning to bound classifier performance
from partially observed labels~\cite{maiapolo2024partial}.
Our bounds instead describe how much two distributions can agree under
constraints on observation and label changes; they do not estimate classifier
accuracy.

\section{Defining Alignment}
\label{sec:problem}

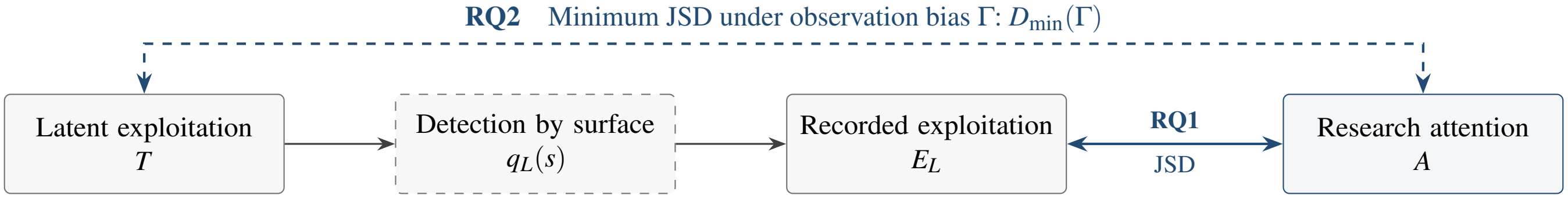
\begin{figure*}[t]
\centering
\begin{tikzpicture}[font=\small,
  stage/.style={draw=black!55, fill=black!3, rounded corners=2pt,
    align=center, inner sep=4pt, minimum height=1.13cm, text width=2.9cm},
  flow/.style={-Stealth,semithick,black!75},
  compare/.style={Stealth-Stealth,thick,res}]
\node[stage] (latent) at (0,0) {Latent exploitation\\$T$};
\node[stage,dashed] (detect) at (4.45,0)
  {Detection by surface\\$q_L(s)$};
\node[stage] (record) at (8.9,0) {Recorded exploitation\\$E_L$};
\node[stage,draw=res,fill=res!5] (research) at (14.55,0) {Research attention\\$A$};
\draw[flow] (latent) -- (detect);
\draw[flow] (detect) -- (record);
\draw[compare] (record) -- node[above,font=\footnotesize]{\textbf{RQ1}}
  node[below,font=\footnotesize]{JSD} (research);
\draw[compare,dashed] (latent.north) -- ++(0,0.57) -|
  node[pos=0.25,above] {\textbf{RQ2}\quad Minimum JSD under observation bias $\Gamma$: $D_{\min}(\Gamma)$}
  (research.north);
\end{tikzpicture}
\caption{Apply the model separately to KEV and Project Zero. RQ1 compares
research with the observed record $L$ using Jensen--Shannon divergence (JSD).
RQ2 asks how close research could be to latent exploitation in that record's
eligible population.}
\label{fig:model}
\end{figure*}

``Research follows the threat'' is vague in four ways: the threat has no single
record, each record sees only part of it, research has no single unit, and a mismatch
can come from where researchers look or from what they find there. We make each
choice explicit, one per research question (RQ). Figure~\ref{fig:model} shows the objects
we compare.

Fix a set $S$ of attack surfaces.
Let $A(s)$ be the share of research attention on surface $s$ and $E_L(s)$ the share of
exploitation recorded by record $L$. Both distributions are conditional on
assignment to one of the eight surfaces. The comparison describes allocation
within those surfaces, so shifts into or out of that set change the denominator.
We report the Jensen--Shannon divergence
$\mathrm{JSD}(A \,\|\, E_L)$ in bits (0 for identical, 1 for disjoint) and, per
surface, the ratio $A(s)/E_L(s)$. Averaging records would obscure
cases such as edge appliances, where the two ratios straddle one.

Each record $L$ defines its own eligible population and time window.
Within that population, detection probability $q_L(s)$ reweights the
latent share of exploited vulnerabilities on surface $s$ to give $E_L(s)$.
Bounding the ratio of the highest to lowest detection probability by
$\Gamma$ gives a set of compatible distributions $T$. We ask how much
bias and how many label changes would bring research into alignment
with one of them.

For the vulnerabilities
that research reports, let $O$ be the number in the exploitation record and $E$ the
number expected if each had the exploitation rate of other vulnerabilities in its
stratum (same year; same year and component type; same vendor; same vendor and year;
same product). A ratio $O/E$ below one under coarse strata and near one under fine
strata, on a common population, would point to which products research studies, not
to the bugs it finds in them; with few events, the comparison may not separate the
two.

At the vendor level, we regress the number
of research-claimed vulnerabilities on exploitation share and on proxies for ease of
study, with the vendor's total vulnerabilities as exposure.

The three comparisons have different benchmarks. We compare surface
divergences with the records' resampling scales, matched counts with $O/E=1$,
and vendor associations with the directional hypotheses recorded before
fitting the vendor model. These benchmarks answer separate questions;
none turns them into a single test of the streetlight explanation.

\section{Data}
\label{sec:data}

We use the \texttt{security-20-v6} snapshot of the
TopVenues corpus~\cite{barbieri2026topvenues}: DBLP records from 20 security venues,
2019--2026, with abstracts for \corpusAbstractCoverage{} of records. We count each DBLP key once. The analysis
keeps four venues: the ACM Conference on Computer and Communications Security
(CCS), the IEEE Symposium on Security and Privacy (S\&P), the USENIX Security
Symposium, and the Network and Distributed System Security Symposium (NDSS).
They contribute \topFourPapers{}
distinct research papers. Bibliographic records also list items that are not papers,
an issue reported for a networking corpus labeled the same way, so before measuring we
fixed a rule that drops posters, demos, workshop front matter and entries of at most four
pages: \filterExcluded{} of \filterLabelled{} entries, all from ACM CCS. Keeping them
leaves the divergence from KEV and from Project Zero unchanged at two decimals
(\filterUnfilteredJsdKev{} and \filterUnfilteredJsdPz{} bits). Because 2026 is partial, we
leave it out of trend statements.

Schloegel et al.\ released the \acadCves{}
CVE identifiers claimed by top-four papers in 2020--2024~\cite{schloegel2025cves}: CVEs
a paper reports as assigned to vulnerabilities its authors found, not CVEs it uses for
evaluation. We call them research-claimed rather than research-found because Schloegel
et al.\ show that some claims have uncertain or disputed impact. Of
these, \ctlNeverPublished{} are absent from the non-rejected National Vulnerability
Database (NVD) records in our
downloaded feeds and \ctlInFeeds{} match. The list follows Schloegel et al.'s
selection of papers, not our main-paper rule, so the vulnerability- and vendor-level
analyses (RQ3, RQ4) rest on their population.

The NVD JSON 2.0 yearly feeds for CVE identifier years
2002--2024~\cite{nist2026nvd} (\ctlNvdTotal{} non-rejected records; SHA-256 of each
feed checked against NVD's published metadata) give each CVE's vendor, product,
component type and references. Keying by identifier year puts KEV and the denominator
on the same clock.

\begin{table}[t]
\centering\small\setlength{\tabcolsep}{4pt}
\begin{tabular*}{\linewidth}{@{\extracolsep{\fill}}lll@{}}
\toprule
 & CISA KEV & Project Zero \\
\midrule
Curator & US agency & Platform vendor \\
Unit & Exploited CVE & In-the-wild zero-day \\
Entries & \kevEntries{} & \pzEntries{} \\
On our surfaces & \recKevSurface{} & \recPzSurface{} \\
CVE years & \recKevYearMin--\recKevYearMax & \recPzYearMin--\recPzYearMax \\
Eligibility & CVE and remedy & Detected zero-days \\
\bottomrule
\end{tabular*}
\caption{Scope and surface coverage of the two exploitation records.}
\label{tab:records}
\end{table}

CISA's KEV catalog (version \kevVersion{}, \kevEntries{} entries) serves
federal enterprise defense and requires both a CVE and a remediation
action~\cite{cisa2026kev}.

Google Project Zero's in-the-wild spreadsheet counts \pzEntries{} detected
zero-day CVEs~\cite{projectzero2026itw}. Eligibility and detection differ between
the records, so each comparison has its own reference population.
Table~\ref{tab:records} sets the two records side by side; RQ2 asks how much their
biases could change the conclusions.

\section{Measurement Methods}
\label{sec:method}

We fix eight surfaces before measuring: network edge
appliances (virtual private network concentrators, firewalls, gateways);
firmware for Internet of Things (IoT) devices and network-attached storage
(NAS); browsers;
operating-system kernels; mobile platforms; document and media clients; enterprise
server software; industrial control. Each exploitation entry takes the first
surface matching its vendor, product or vulnerability name. For unmatched
entries we check the description and product for server software.
\kevUnassigned{} KEV entries remain unassigned. Two checks separate
rule order from the information available to the rule. First, we
give enterprise software priority. Second, we disable vendor
matches for edge appliances alone, retaining product and
vulnerability names and all fallback rules. This distinguishes
a gateway identified by its product name from a product assigned
to the perimeter solely because its vendor sells gateways.

A paper that mentions ``VPN''
is not necessarily about VPNs; in a sample we read, the word appears in
website-fingerprinting papers. We therefore assign each paper one primary target with a
written codebook (twelve labels: the eight surfaces plus hardware, ML systems, other
systems and none; four tie-breaking rules). A locally run open-weight model
(Qwen~3.6, temperature 0, fixed seed) applies the codebook to title and abstract and
must quote the evidence it used. Mistral Small~3.2 applies the same codebook
to the same text. A title-only keyword rule serves as a third instrument and
applies the surface patterns in the same precedence as the exploitation rules and
assigns non-surface when nothing matches; it shares no component with the model.
\lblInvalid{} of \lblPapers{} model outputs were invalid; we exclude them.
Intervals come from 2,000 bootstrap resamples of papers; the noise floor of each record
is the 95th percentile of its divergence from multinomial resamples of itself, that
is, how far a record of that size moves by sampling chance alone. It is a scale for
reading distances, not a significance threshold.

For each stratum scheme we
compute, from all CVEs outside the research set, the share in KEV, and sum these over
research CVEs to get the expected count $E$. The interval for $O/E$ is the exact
(Garwood) Poisson interval for $O$ divided by $E$. This is conditional on
the observed reference rates used to compute $E$; it does not propagate
uncertainty in those rates.
Because each scheme can standardize a different subset of research CVEs, we also
report all schemes on their common support. We restrict the targets only: a
research-claimed CVE left out of the common-support cohort never becomes a control.

We specified the hypotheses, variables, model and three robustness
checks before fitting. The unit is the NVD
vendor with at least 20 CVEs. The outcome is the vendor's research-claimed CVEs; the
exposure is its total CVEs; the predictors are the KEV share, the share of CVEs whose
references point to public source code (repository hosts or commit URLs), and the
share whose vulnerable configuration needs hardware. We fit a negative-binomial model
with standardized predictors. We repeat the analysis with a 50-CVE threshold,
with Poisson regression and robust errors, and without the five most-studied vendors.

The bias constraint is linear in the latent
distribution \(T\): \(T(s)E_L(t) \le \Gamma\,T(t)E_L(s)\) for every pair of surfaces
the record supports. Jensen--Shannon divergence is convex in \(T\), so \(D_{\min}(\Gamma)\)
is a convex program. We solve it numerically with an interior-point conic solver.
An independent multi-start quasi-Newton search over \(q\) agrees with the computed values to within \certGap{}
bits, and the largest primal constraint violation is \certPrimal{}. Bisection on \(\Gamma\) locates where the minimum meets the noise floor. The
joint analysis adds the research distribution as a second variable: \(k\) papers may
carry a wrong surface (an \(\ell_1\) budget on the counts) or may have been left
outside the eight surfaces. JSD is jointly convex and the constraints stay linear, so
we solve the same convex problem for each budget \(k\). We check the
threshold in both directions: a feasible solution with integer paper counts
reaches the floor at \(k\), and the numerical optimum of the continuous
relaxation at \(k-1\) stays above it. For the two headline KEV thresholds at
\(\Gamma=2\), we run the relaxation with both Clarabel and SCS and directly
check the whole-paper allocation and the latent distribution. The noise floor is a descriptive
threshold (it measures how far a record of that size moves under resampling); it is
not a test of alignment, so we also report \(\Gamma\) for exact alignment, which needs
no threshold. We dropped the lag analysis we had planned: seven
complete years of attention cannot support change-point inference, and the year of a
CVE identifier is not the year of its exploitation.

\section{RQ1: Research and Exploitation by Surface}
\label{sec:rq1}

\finding{1}{Qwen assigns \lblShareEdge{} of surface papers to edge
appliances, above Project Zero (\pzShareEdge{}) and below KEV with
(\kevShareEdge{}) or without (\noVendorKevShare{}) edge vendor matches.}

\begin{table*}[t]
\centering\small\setlength{\tabcolsep}{6pt}
\begin{tabular*}{\linewidth}{@{\extracolsep{\fill}}lrrrrr@{}}
\toprule
& \multicolumn{2}{c}{Exploitation records} & \multicolumn{3}{c}{Research papers} \\
\cmidrule(lr){2-3}\cmidrule(l){4-6}
Surface & KEV & Project Zero & Qwen (95\% CI) & Mistral (95\% CI) & Title rule \\
\midrule
Enterprise servers & \kevShareEnterprise & \pzShareEnterprise & \lblShareEnterprise{} (\lblShareEnterpriseLow--\lblShareEnterpriseHigh) & \teaserMistralEnterprise & \lblRuleEnterprise \\
OS kernels & \kevShareOs & \pzShareOs & \lblShareOs{} (\lblShareOsLow--\lblShareOsHigh) & \teaserMistralOs & \lblRuleOs \\
Edge appliances & \kevShareEdge & \pzShareEdge & \lblShareEdge{} (\lblShareEdgeLow--\lblShareEdgeHigh) & \teaserMistralEdge & \lblRuleEdge \\
Browsers & \kevShareBrowser & \pzShareBrowser & \lblShareBrowser{} (\lblShareBrowserLow--\lblShareBrowserHigh) & \teaserMistralBrowser & \lblRuleBrowser \\
Document clients & \kevShareClient & \pzShareClient & \lblShareClient{} (\lblShareClientLow--\lblShareClientHigh) & \teaserMistralClient & \lblRuleClient \\
IoT / NAS firmware & \kevShareIot & \pzShareIot & \lblShareIot{} (\lblShareIotLow--\lblShareIotHigh) & \teaserMistralIot & \lblRuleIot \\
Mobile & \kevShareMobile & \pzShareMobile & \lblShareMobile{} (\lblShareMobileLow--\lblShareMobileHigh) & \teaserMistralMobile & \lblRuleMobile \\
Industrial control & \kevShareIcs & \pzShareIcs & \lblShareIcs{} (\lblShareIcsLow--\lblShareIcsHigh) & \teaserMistralIcs & \lblRuleIcs \\
\bottomrule
\end{tabular*}
\caption{Surface shares by record and classifier, with 95\% bootstrap confidence intervals (CI) for both models.}
\label{tab:pilot}
\end{table*}

\begin{figure}[t]
\centering
\begin{tikzpicture}
\begin{axis}[width=\dimexpr\columnwidth+14pt\relax, height=3.9cm, xmin=2018.7, xmax=2025.3,
  xtick={2019,...,2025}, xticklabel style={/pgf/number format/1000 sep=},
  ymin=0, ymax=30, ytick={0,10,20,30},
  ylabel={Edge-appliance share (\%)}, ymajorgrids, grid style={black!12},
  legend style={font=\footnotesize, at={(0.5,-0.15)}, anchor=north, draw=none},
  legend cell align=left, tick label style={font=\footnotesize},
  label style={font=\footnotesize}]
\addplot[semithick, mark=*, mark size=2pt, kev] coordinates {\plotKevEdge};
\addplot[semithick, mark=triangle, mark size=2.4pt, mark options={solid, fill=white},
  densely dashed, kev] coordinates {\plotCohortAddedKevEdge};
\addplot[semithick, mark=square*, mark size=1.8pt, res,
  error bars/.cd, y dir=both, y explicit] coordinates {\plotLblEdgeCi};
\legend{KEV (CVE identifier year), KEV (catalog entry year), Qwen (publication year)}
\end{axis}
\end{tikzpicture}
\caption{Annual edge-appliance shares by publication year and two KEV dates.
Bars show 95\% bootstrap intervals for papers.}
\label{fig:edge}
\end{figure}
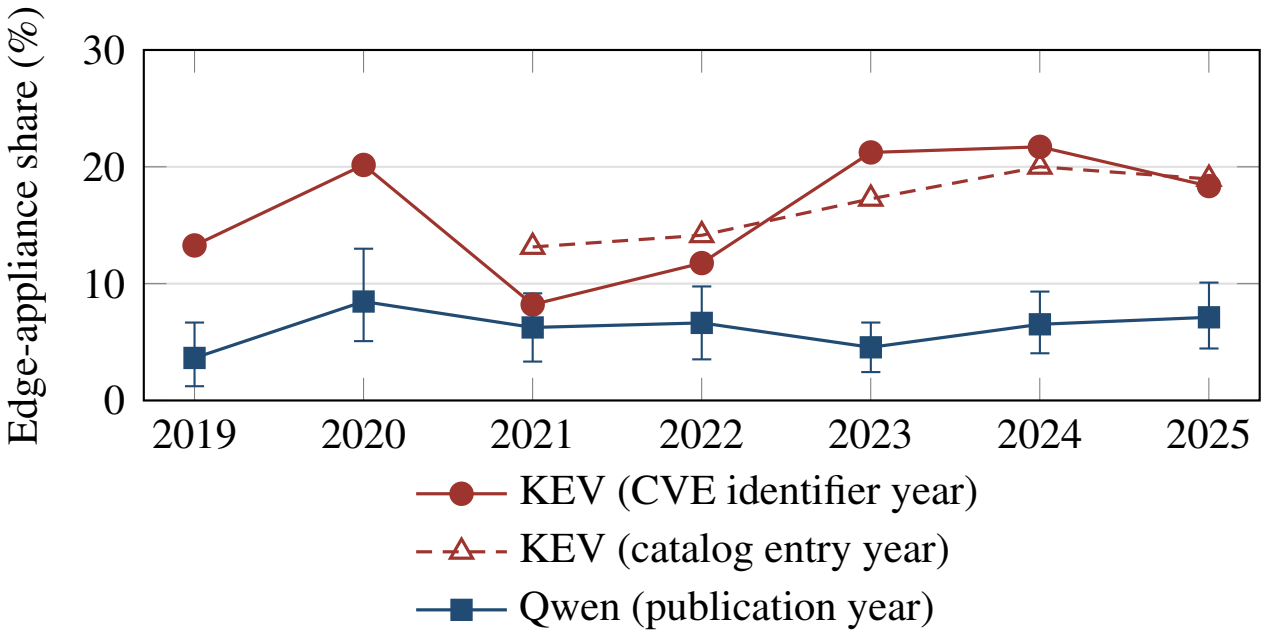

KEV and Project Zero diverge by \lblJsdKevPz{} bits. The Qwen distribution
diverges from KEV by \lblJsdKev{} (\lblJsdKevLow{}--\lblJsdKevHigh{}) and
from Project Zero by \lblJsdPz{} (\lblJsdPzLow{}--\lblJsdPzHigh{}).
Each distance exceeds the corresponding resampling references
(\lblFloorKev{} and \lblFloorPz{} bits) by more than an order of magnitude.
Browsers illustrate the reverse contrast: their share rises from
\kevShareBrowser{} in KEV to \pzShareBrowser{} in Project Zero.
The choice of record can thus reverse which systems appear understudied.

Table~\ref{tab:pilot} compares the shares within the eight surfaces. The Qwen
column uses the \lblSurfacePapers{} papers assigned to a surface. Edge appliances
account for \lblShareEdge{} of those papers (\lblShareEdgeLow{}--\lblShareEdgeHigh{})
and \kevShareEdge{} of KEV. The contrast persists if we retain the
\kevUnassigned{} unassigned entries in KEV (\kevEdgeOfAll{}) or classify papers
by title only (\lblRuleEdge{}). Enterprise servers
follow the same pattern (\lblShareEnterprise{} against \kevShareEnterprise{}).
The annual gap is not concentrated in one year (Figure~\ref{fig:edge}). Edge
appliances account for \kevEdgeYearMin{} to \kevEdgeYearMax{} of KEV entries
by identifier year and \lblEdgeYearMin{} to \lblEdgeYearMax{} of surface papers
by publication year. In each year, at least one KEV dating scheme places the
edge share above the research interval.

The contrast reverses for some surfaces. IoT draws more attention
(\lblShareIot{}) than either record shows exploitation (\kevShareIot{} and
\pzShareIot{}); mobile draws more than KEV (\lblShareMobile{} against
\kevShareMobile{}) and less than Project Zero (\pzShareMobile{}).
The zero for IoT describes what Project Zero recorded during this
period. Estimating how often devices were compromised would also
require counts of exposed devices and incidents.

The pattern holds in each of the four venues taken alone:
edge appliances are \lblVenueEdgeMin{}--\lblVenueEdgeMax{} of surface papers and
enterprise servers \lblVenueEnterpriseMin{}--\lblVenueEnterpriseMax{}, and each venue
diverges from KEV by \lblVenueJsdMin{}--\lblVenueJsdMax{} bits.

Research attention covers 2019--2026, while KEV reaches back
two decades. Restricting both sides to 2019--2025, papers by publication year
(\cohortResPapers{} surface papers, edge \cohortResEdge{}) and records by CVE
identifier year (KEV \cohortKevEntries{} entries, edge \cohortKevEdge{}; Project Zero
\cohortPzEntries{}), gives divergences of \cohortBothKevJsd{} and \cohortBothPzJsd{}
bits. An identifier year is not the year of exploitation, so we also date KEV by the
year it added each entry (\cohortAddedYears{}, \cohortAddedKevEntries{} entries): edge
appliances are \cohortAddedKevEdge{} of it against \cohortAddedResEdge{} of research, and
the divergence is \cohortAddedKevJsd{} bits (\cohortAddedKevJsdMin{}--\cohortAddedKevJsdMax{}
in single years). Project Zero dates discovery for only \cohortAddedPzDated{} of its
\cohortAddedPzRows{} rows, too few for the same check.

Merging categories can only shrink a
Jensen--Shannon divergence, so coarser taxonomies are a conservative test. With four
groups fixed before computing (enterprise-facing: edge and enterprise; end-user:
browser, client, mobile; embedded: IoT and industrial control systems (ICS);
operating systems), research diverges
from KEV by \taxFourKev{} bits and from Project Zero by \taxFourPz{}: enterprise-facing
systems are \taxEntKev{} of KEV and \taxEntRes{} of research. Split only into
organization-run systems (edge, enterprise, ICS) and the rest, the divergences are
\taxTwoKev{} and \taxTwoPz{} bits.

Before labeling, we fixed a replication population:
the \repPapers{} papers of five security venues rated A in the CORE conference
ranking, outside the top four (ACSAC,
AsiaCCS, EuroS\&P, RAID and ESORICS), labeled with the same model and codebook. Of
their \repSurface{} surface papers, \repShareEdge{} target edge appliances
(\repShareEdgeLow{}--\repShareEdgeHigh{}) and \repShareEnterprise{} enterprise servers,
against \kevShareEdge{} and \kevShareEnterprise{} of KEV. The divergence from KEV is
larger than in the top four (\repJsdKev{} bits, \repJsdKevLow{}--\repJsdKevHigh{}),
and the two research populations are closer to each other (\repJsdTopFour{} bits)
than either is to an exploitation record. The divergence is not a property of the
four most selective venues.

We measure the instrument as well as
the field. A second model family (Mistral Small~3.2, 24B, same codebook, same prompt)
labeled all \gfourPapers{} papers, and the title-only rule is the third instrument.
The two models agree on \gfourRawAgree{} of papers (Cohen's \(\kappa=\gfourKappa{}\),
from \gfourKappaSurfaceMin{} to \gfourKappaSurfaceMax{} by surface); the first model and
the rule on \lblRawAgree{} (\(\kappa=\lblKappa{}\)). Of the \lblDisagree{}
model--rule disagreements, \lblDisagreeSilent{} are papers whose title names no surface.
Among valid pairs, one distinction accounts for \instLargestCell{} of
\instDisagreements{} disagreements: Qwen places the paper outside the eight
surfaces and Mistral assigns it to enterprise software. The next most
frequent disagreement occurs \instSecondCell{} times.

All three instruments put research closer to KEV than to Project Zero
in Jensen--Shannon divergence (Table~\ref{tab:instruments}).
Edge appliances, document
clients and enterprise servers receive a smaller share of research than of KEV, and IoT
and mobile a larger one. The choice of instrument matters more for KEV:
divergence ranges from \instMistralJsdKev{} to \instRuleJsdKev{} bits,
compared with \instRuleJsdPz{} to \instQwenJsdPz{} for Project Zero.
The records diverge from each other at least as much as research
diverges from either in JSD.

The title rule illustrates why the distance matters. JSD puts it
closer to KEV (\instRuleJsdKev{} versus \instRuleJsdPz{} bits), but
total variation puts it closer to Project Zero (0.378 versus 0.434).
Total variation measures how much probability mass must move for
two distributions to coincide. JSD measures how much the surface
reveals about the source under equal prior weights. For Qwen
versus KEV, both alternative distances exceed their resampling
references: \revTwoTvQwenKev{} versus \revTwoTvFloorKev{} for total
variation and \revTwoHelQwenKev{} versus \revTwoHelFloorKev{} for
Hellinger distance.
Excluding enterprise servers in the preregistered comparison
leaves a gap (\instQwenJsdKevSeven{} versus \instMistralJsdKevSeven{}
bits). At \(\Gamma=2\), the minimum edits fall from \instQwenReclTwoKev{}
to \instQwenReclTwoKevSeven{} for Qwen but barely change for Mistral
(\instMistralReclTwoKev{} to \instMistralReclTwoKevSeven{}).
With Qwen labels fixed, a detection ratio of \instQwenEdgeClosesKev{}
suffices for edge parity with KEV. Aligning all eight shares
requires a ratio of \instQwenGammaExactKev{}.

We checked the evidence each model quoted against the title
and abstract, folding case, punctuation and whitespace and
matching each fragment separated by an ellipsis. We found
\teaserBudget{} mismatches among 1,974 nonempty Qwen quotes
and \gfourBudget{} among 2,504 Mistral quotes. One more Qwen
paper lacks a usable quote. Keeping only matches gives edge shares of 6.0\%
and 6.6\%, respectively. Divergence from KEV is 0.125 and
0.051 bits. A literal match establishes that the words occur
in the input. The author sample tests whether they identify
the paper's primary target.

\begin{table*}[t]
\centering\footnotesize\setlength{\tabcolsep}{3pt}
\begin{tabular*}{\linewidth}{@{\extracolsep{\fill}}lrrrrrrrrrr@{}}
\toprule
& \multicolumn{2}{c}{JSD (bits)} & \multicolumn{3}{c}{KEV: all surfaces} &
\multicolumn{2}{c}{KEV: edge only} & \multicolumn{3}{c}{KEV: excluding enterprise} \\
\cmidrule(lr){2-3}\cmidrule(lr){4-6}\cmidrule(lr){7-8}\cmidrule(l){9-11}
Instrument & KEV (95\% CI) & P0 & \(\Gamma^\ast\) & \(\Gamma_{\mathrm{exact}}\) &
Edits & Paper share & Parity \(\Gamma\) &
JSD (bits) & \(\Gamma^\ast\) & Edits \\
\midrule
Qwen 3.6 & \instQwenJsdKev{} (\instQwenJsdLowKev--\instQwenJsdHighKev) & \instQwenJsdPz &
\instQwenGammaStarKev & \instQwenGammaExactKev & \instQwenReclTwoKev &
\instQwenShareEdge & \instQwenEdgeClosesKev & \instQwenJsdKevSeven &
\instQwenGammaStarKevSeven & \instQwenReclTwoKevSeven \\
Mistral 3.2 & \instMistralJsdKev{} (\instMistralJsdLowKev--\instMistralJsdHighKev) &
\instMistralJsdPz & \instMistralGammaStarKev & \instMistralGammaExactKev &
\instMistralReclTwoKev & \instMistralShareEdge &
\instMistralEdgeClosesKev & \instMistralJsdKevSeven & \instMistralGammaStarKevSeven &
\instMistralReclTwoKevSeven \\
Title rule & \instRuleJsdKev{} (\instRuleJsdLowKev--\instRuleJsdHighKev) & \instRuleJsdPz &
\instRuleGammaStarKev & \instRuleGammaExactKev & \instRuleReclTwoKev &
\instRuleShareEdge & \instRuleEdgeClosesKev & \instRuleJsdKevSeven &
\instRuleGammaStarKevSeven & \instRuleReclTwoKevSeven \\
\bottomrule
\end{tabular*}
\caption{Divergence and sensitivity by instrument. With labels fixed, \(\Gamma^\ast\) reaches the KEV resampling reference and
\(\Gamma_{\mathrm{exact}}\) aligns all shares. Edits count the fewest label changes needed to reach the reference at \(\Gamma=2\).}
\label{tab:instruments}
\end{table*}

\subsection{Calibration against the author reference}

The author labeled \gsixLabels{} titles and abstracts without seeing the
models' labels or the sampling strata. A random stratum of 120 papers
estimates agreement and calibrates the distributions. The other 80 papers
come from disagreements between the two models and diagnose their
boundaries. In the 50-paper cell where Qwen assigns a non-surface label
and Mistral assigns enterprise, the author agrees with Qwen in
\gsixDCellQwen{} cases, Mistral in \gsixDCellMistral{}, and neither in
\gsixDCellNeither{}. These counts describe the sampled cell.

The targeted cases locate disagreements; only the random stratum
supports population estimates. As a baseline, the author's labels in
that stratum alone give a divergence from KEV of 0.059 bits, with a
95\% bootstrap range of 0.032--0.201 bits. The calibrated ranges in
Table~\ref{tab:calibration} are narrower. Using model predictions across
the corpus reduces dispersion in this resampling comparison; it does
not verify the author's labels or establish lower bias.

We pool the four non-surface labels. Within each model category,
we estimate author-label proportions from the random sample, apply
them to the full category count and normalize over the eight surfaces.
A category missing from the sample or a bootstrap draw retains its
model label. Only industrial control is absent from the original random
sample for both models. Assigning its full mass to each category in
turn, holding other rows fixed, yields JSD ranges of \gsixQwenMissingRange{}
bits for Qwen and \gsixMistralMissingRange{} for Mistral against KEV.

An exploratory check varies the 120 reference labels, keeping model
rows fixed. To cross edge share \(t\), the calibrated edge count minus
\(t\) times the calibrated surface count must change sign. Contributions
add, so we sort each item's maximum gain toward reversal in descending
order and take the shortest sufficient prefix. Exceeding KEV takes
three reference changes for Qwen and two for Mistral, but only one
per model without edge vendor matches. Falling below Project Zero
takes three for each. These thresholds measure leverage, not error
rates. The same edits can move both estimates. All three papers the
author labeled as browser studies also received that label from both
models. Each carries a weight of \(257/4\) papers for Qwen and
\(268/3\) for Mistral. Reassigning one to edge would raise
Qwen's estimate to 11.5\% and Mistral's to 15.9\%, both above the
revised KEV share of \noVendorKevShare{}. Reassigning all three would
put both above the original \kevShareEdge{}, at 19.5\% and 27.1\%.

We next removed observations instead of changing labels.
We refit calibration for each of the 120 single deletions and
7,140 pairs, holding model populations fixed. No single deletion
reverses the comparison with the narrower KEV rule. Only one
pair does so for Mistral and none for Qwen. The author assigned
just one of three papers in Mistral's client row to a surface
(client) and one of 65 in its non-surface row (enterprise).
Removing these two papers eliminates both rows' contributions
to the denominator, \(166/3+3594/65\) estimated papers.
The edge count stays at 162, yet its share rises from 10.2\%
to 11.0\%, just above KEV's 10.8\%. Neither paper carries
an edge label.

\begin{table}[t]
\centering\small\setlength{\tabcolsep}{4pt}
\begin{tabular*}{\linewidth}{@{\extracolsep{\fill}}lrr@{}}
\toprule
Quantity & Qwen & Mistral \\
\midrule
Nine-category agreement & \gsixQwenAccNine & \gsixMistralAccNine \\
Cohen's \(\kappa\) & \gsixQwenKappaNine & \gsixMistralKappaNine \\
Disagreement on assigned surfaces & \gsixQwenSurfErr & \gsixMistralSurfErr \\
Raw JSD to KEV (bits) & \instQwenJsdKev & \instMistralJsdKev \\
Calibrated JSD to KEV (bits) & \gsixQwenCorrJsdKev & \gsixMistralCorrJsdKev \\
\quad 95\% bootstrap interval & \gsixQwenCorrJsdKevLow--\gsixQwenCorrJsdKevHigh &
\gsixMistralCorrJsdKevLow--\gsixMistralCorrJsdKevHigh \\
Calibrated edge share & \gsixQwenCorrShareEdge & \gsixMistralCorrShareEdge \\
Estimated disagreement budget & \gsixQwenBudget & \gsixMistralBudget \\
Minimum changes at \(\Gamma=2\) & \instQwenReclTwoKev & \instMistralReclTwoKev \\
\bottomrule
\end{tabular*}
\caption{Author-reference calibration and the KEV sensitivity threshold.
The minimum is computed from raw model labels.}
\label{tab:calibration}
\end{table}

Table~\ref{tab:calibration} shows why point calibration and a worst-case
bound give different answers. On the same 120 random papers, both models
agree with the author on 90 nine-category labels. Only Qwen agrees on 14,
only Mistral on four, and neither on 12. Surface disagreement counts
only papers to which the model assigned a surface. Calibration uses the
disagreements observed in the random stratum. Qwen's divergence from
KEV falls, and Mistral's increases slightly. Both intervals sit above the
KEV resampling reference. The worst-case analysis instead lets the
disagreement budget concentrate on the labels with greatest effect. The
estimated budgets exceed the corresponding thresholds at \(\Gamma=2\).
Holding the calibrated allocations fixed and varying only observation
bias gives breakpoints of \(\Gamma^\ast=\gsixQwenCorrGammaStar{}\) for
Qwen and \(\Gamma^\ast=\gsixMistralCorrGammaStar{}\) for Mistral.
On a second blind pass, the same author repeated 115 of 120
random labels (Cohen's \(\kappa=0.91\)). Three papers entered
the eight surfaces and two left. All three browser labels stayed
fixed, but one of the three edge papers moved outside the eight
surfaces. Calibrated edge shares fell from \gsixQwenCorrShareEdge{}
to 4.8\% for Qwen and from \gsixMistralCorrShareEdge{} to 6.7\%
for Mistral. Across all eight surfaces, divergence from KEV
rose from 0.076 to 0.078 bits for Qwen and from 0.063 to
0.066 bits for Mistral.

\subsection{How the catalog rule changes the edge gap}
Vendor names matter more than rule order. Giving enterprise
software priority moves \precKevReassigned{} entries and changes
the KEV edge share from \precKevEdgeReg{} to \precKevEdgeEntFirst{}.
Both models' divergences from KEV stay unchanged to two decimal
places. Removing edge vendor matches instead changes the KEV
denominator while leaving Project Zero at \noVendorPzEdge{} of
\noVendorPzAssigned{} (\noVendorPzShare{}).

The edge comparison shows how the two classification choices
interact. With the original KEV rule, calibration moves Mistral's
paper share from \instMistralShareEdge{} to \gsixMistralCorrShareEdge{}.
Removing vendor matches from the edge rule (\S\ref{sec:method})
then reduces the catalog share from \kevShareEdge{} to
\noVendorKevShare{} (164 of 1,517). The gap against the same
calibrated estimate shrinks from 7.0 to 0.6 percentage points.
For Qwen, the corresponding gaps are 9.7 and 3.4 points.
Both rankings survive, but the estimated shortfall depends on
how we classify each side of the comparison.

Of the 106 entries leaving the edge category, 33 move to enterprise
software, 15 to operating systems and four to IoT. The remaining 54
leave the denominator. Subtracting all 106 from the numerator alone
would give 164 of 1,571 (10.4\%), understating the revised share.
A change to one category thus changes the measured shares even
of categories that receive no new entries.

Rezaei et al.~\cite{rezaei2026lliot} evaluate a language model
against expert labels to distinguish IoT vulnerabilities from
other CVEs. We ask how the edge comparison changes when a model
replaces the catalog rules. We gave Azure GPT-5.4 the 762 distinct
vendor and product pairs without rule labels or vulnerability
descriptions.
Weighting each pair by its catalog frequency puts 232 of 1,603
assigned entries at the edge (14.5\%). Both methods place 199
entries there. Even counting every other entry as non-edge gives
199 of 1,815 (11.0\%), above both raw paper shares
(Table~\ref{tab:products}).

Restricting the rules to the same names leaves the overlap at
199. The rule-based edge share rises to 18.6\% even though the
edge count falls by one: the rules can now assign 126 fewer
entries to the eight surfaces.

The fall from 270 to 232 edge entries conceals changes in both
directions. Of 71 entries leaving the edge category, 42 move to
enterprise software. Of 33 entering it, 21 come from IoT.
The two largest transfers thus involve different boundaries:
distinguishing a gateway from a server application and enterprise
equipment from a consumer device. A check confined to products
already labeled as gateways would miss the second boundary.

\subsection{Sensitivity to text and venue coverage}
We checked whether gaps in the abstract snapshot account for the
surface result. For \textAuditPrefix{} of the \textAuditChecked{} USENIX
Security papers, the stored abstract is a strict prefix of the longer
text on the publisher page after case and punctuation normalization.
Removing these records and papers whose abstract openings differ
excludes \textAuditBroad{} records before label filtering. The remaining
papers diverge from KEV by \textAuditQwenRestricted{} and
\textAuditMistralRestricted{} bits under Qwen and Mistral, respectively.
Removing the venue altogether gives \textAuditQwenWithoutUsenix{} and
\textAuditMistralWithoutUsenix{} bits. A separate test removes affiliation
blocks from \textAuditPairs{} abstracts and relabels them. Qwen changes
\textAuditQwenChanged{} labels and Mistral changes \textAuditMistralChanged{};
no divergence to either record changes by more than
\textAuditMaxDelta{} bit.

In the five additional venues, the divergences from KEV are \repJsdKev{}
bits under Qwen and \repMJsdKev{} under Mistral. Restricting those venues
to the subset outside RAID and ACSAC gives \repNoTruncJsdKev{} and
\repMNoTruncJsdKev{} bits. This check changes the research population
while keeping the record and taxonomy fixed.

\section{RQ2: Observation Bias and Label Error}
\label{sec:bias}

A federal defender may detect exploitation of a gateway more
readily than exploitation of a phone. How large would that
difference have to be to explain Table~\ref{tab:pilot}? A bias
ratio of \(\Gamma=2\) allows detection probabilities to differ by
at most a factor of two. If KEV records an exploited gateway
twice as readily as an exploited phone, the underlying ratio of
phones to gateways is twice the recorded ratio. We search over
all admissible detection rates on the eight surfaces, first
holding labels fixed and then allowing them to change.
In each case, aligning the edge share is a different test from aligning
the full distribution.

Let \(T\) be the latent distribution, over surfaces, of distinct
vulnerabilities exploited in the record's eligible population and window. It is not
attack volume, victims or harm; the records identify none of these. Let \(q_L(s)\) be
the probability that record \(L\) observes exploitation on surface \(s\). The record
shows \(E_L(s) = q_L(s)\,T(s) / \sum_u q_L(u)\,T(u)\), so every latent distribution
consistent with it has the form \(T(s) \propto E_L(s)/q_L(s)\), and \(T\) is not
identified~\cite{manski2003partial}. We bound the mechanism by
\(\Gamma = \max_s q_L(s) / \min_s q_L(s)\) and compute
\(D_{\min}(\Gamma) = \min_T \mathrm{JSD}(A, T)\) over every latent distribution the
bound admits. The admissible set grows with \(\Gamma\), so \(D_{\min}\) can only fall.
When every surface has positive mass in both \(A\) and \(E_L\), exact alignment
(\(T=A\)) needs \(q_L \propto E_L/A\), that is
\(\Gamma_{\mathrm{exact}} = \max_s (E_L(s)/A(s)) / \min_s (E_L(s)/A(s))\).

\begin{figure}[t]
\centering
\begin{tikzpicture}
\begin{semilogxaxis}[width=\dimexpr\columnwidth+6pt\relax, height=4.4cm, xmin=0.93, xmax=54,
  xtick={1,2,5,10,20,50}, xticklabels={1,2,5,10,20,50},
  ymin=-0.015, ymax=0.32, ytick={0,0.1,0.2,0.3}, ylabel={$D_{\min}$ (bits)}, xlabel={Bias ratio $\Gamma$},
  legend style={font=\footnotesize, at={(0.5,1.02)}, anchor=south, draw=none},
  legend columns=2, legend cell align=left, tick label style={font=\footnotesize},
  label style={font=\footnotesize}]
\addplot[mark=*, mark indices={1,2,3,4,5,8}, semithick, kev,
  legend image post style={mark indices={2}}] coordinates {\plotDminKev};
\addplot[mark=triangle*, semithick, pz] coordinates {\plotDminPz};
\addplot[densely dashed, kev!85, domain=1:50, samples=2] {\plotFloorKev};
\legend{Qwen vs.\ KEV, Qwen vs.\ Project Zero, KEV resampling reference}
\draw[black!35] (axis cs:2,0) -- (axis cs:2,0.32)
  node[pos=0.94, left, font=\scriptsize, black!60] {$\Gamma=2$};
\draw[kev!65] (axis cs:\certGammaStar,\plotFloorKev) -- (axis cs:\certGammaStar,0.039);
\draw[kev!65] (axis cs:\gammaExactKev,0) -- (axis cs:\gammaExactKev,0.039);
\node[draw=kev, fill=white, thick, circle, inner sep=1.6pt]
  at (axis cs:\certGammaStar,\plotFloorKev) {};
\node[draw=kev, fill=white, thick, rectangle, inner sep=1.6pt]
  at (axis cs:\gammaExactKev,0) {};
\node[font=\scriptsize, kev, anchor=south east, inner sep=1pt]
  at (axis cs:\certGammaStar,0.039) {Reference: \certGammaStar};
\node[font=\scriptsize, kev, anchor=south west, inner sep=1pt]
  at (axis cs:\gammaExactKev,0.039) {Exact: \gammaExactKev};
\end{semilogxaxis}
\end{tikzpicture}
\caption{Minimum JSD with Qwen labels fixed. The open circle marks the
KEV reference (\instQwenFloorKev{} bits). The square marks exact alignment.
The Project Zero curve holds observed support fixed.}
\label{fig:bias}
\end{figure}
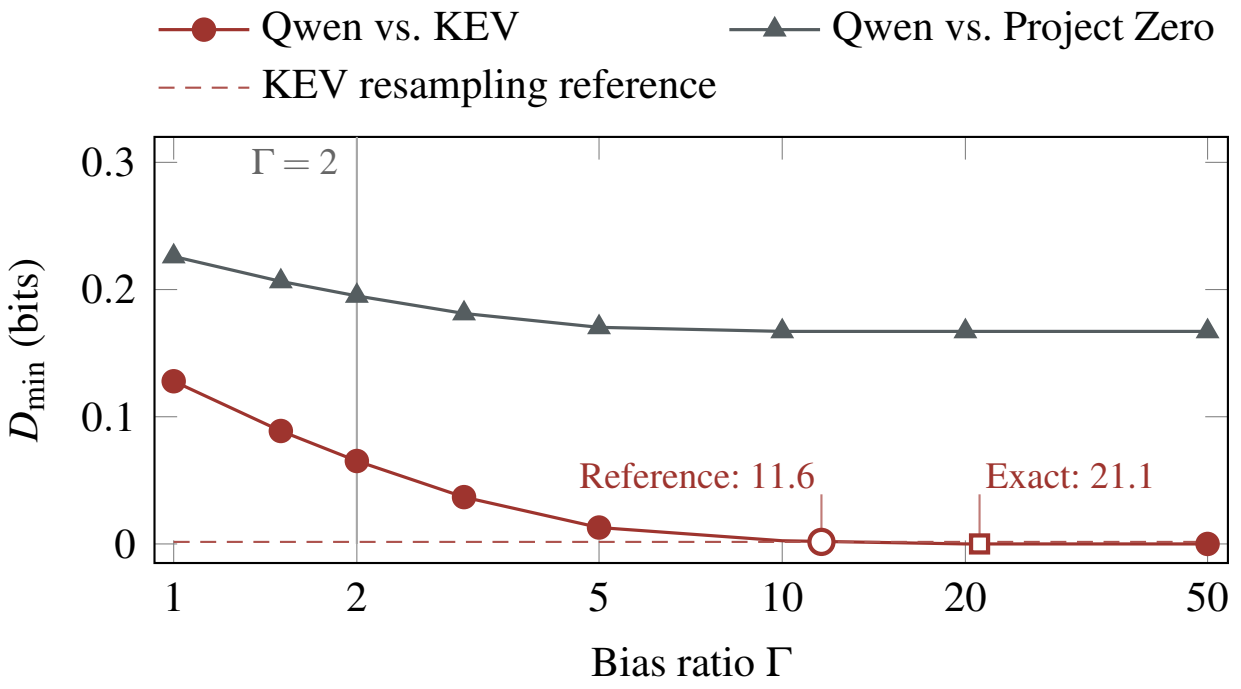

Figure~\ref{fig:bias} shows
the bound. Under KEV, \(D_{\min}\) falls from \lblJsdKev{} bits with no bias to
\biasDminTwo{} at \(\Gamma=2\), \biasDminThree{} at 3 and \biasDminFive{} at 5. It
reaches the record's noise floor (\lblFloorKev{}) only near
\(\Gamma=\certGammaStar{}\), and zero at \(\Gamma_{\mathrm{exact}}=\gammaExactKev{}\).
With Mistral's uncalibrated labels held fixed, \(D_{\min}\) is
\instMistralDminTwoKev{} bits at
\(\Gamma=2\) and reaches the floor near \(\Gamma=\instMistralGammaStarKev{}\); under the
rule, near \(\Gamma=\instRuleGammaStarKev{}\) (Table~\ref{tab:instruments}).
With Project Zero's observed support held fixed, reweighting alone cannot
close the gap. The record has no entries for \pzUnseenSurfaces{} surfaces
(IoT and industrial control) that together account for \pzUnseenResearch{}
of Qwen-labeled surface papers. Under fixed support, the minimum
divergence stays above \pzLimit{} bits. We examine a separate scenario
that admits latent mass on those surfaces below. For one surface the
break-even has a closed form: the edge gap closes if KEV records edge exploitation
\biasBreakEdge{} times as readily as exploitation on all other surfaces combined; the
figure is \biasBreakEnterprise{} for enterprise servers and \biasBreakClient{} for
document clients. A break-even aligns one share, not the distribution. We check the
arithmetic, its monotonicity in the bias and the two instances that bracket the edge
break-even in Lean~4 (Open Science appendix). The break-even is a
threshold on relative detection, not an estimate of how KEV detects
exploitation.

\finding{2}{With twofold observation bias, \jointEdgeReclTwo{} Qwen
label changes suffice to align the edge share with KEV. Reaching the
KEV resampling reference across all eight surfaces takes
\jointKevReclTwo{} changes.}

The two threats can act at once: KEV may
over-record edge appliances while the labeler under-counts papers on them.
Table~\ref{tab:joint} gives, for each \(\Gamma\), the fewest label changes that bring
  the joint minimum to the noise floor. With
no bias, \jointKevReclOne{} of \lblSurfacePapers{} Qwen surface labels must
change. At \(\Gamma=2\), Mistral requires \instMistralReclTwoKev{} changes.
For Project Zero, Qwen still requires \jointPzReclTen{} changes at
\(\Gamma=10\) on fixed support. For the edge share alone, adding
\misMissedEdge{} omitted edge papers suffices under unbiased KEV;
at \(\Gamma=3\), reclassifying \jointEdgeReclThree{} papers suffices.
Pooling surfaces changes which errors matter. At \(\Gamma=2\), the
separate thresholds are \teaserRelabelEdge{} for edge appliances and \teaserRelabelEnterprise{}
for enterprise servers, but \teaserRelabelEnterpriseFacing{} for the two taken together.

Does the author sample contain the kinds of corrections needed?
We test this separately from their frequency. An edit moves one
paper from its model category to another category, including entry
to or exit from the eight surfaces. Call a direction observed if it
occurs at least once among the 120 random pairs. We allow any number
of edits in each observed direction within the total budgets of
659 and 1,139 (Table~\ref{tab:calibration}). This lets
even a single example apply to an entire model category.

At \(\Gamma=2\), reaching the KEV reference still takes at least
66 Qwen or 27 Mistral edits in unobserved directions. The source
of this constraint is a gap in the sample: neither model assigned
a sampled paper to industrial control. Allowing that row alone
to change freely suffices: move 46 Qwen papers to edge and 20 to
client, or 27 Mistral papers to edge, alongside observed directions.
The restriction therefore depends on a sampling zero.

Catalog assignment supplies another route. Keeping the original KEV
reference fixed, we allow any of the 244 unassigned entries to join
any surface before reweighting. With paper edits confined to observed
directions, at least 67 additions for Qwen or 20 for Mistral are
necessary. Assigning those counts to industrial control suffices
(appendix). These are stress tests, not estimates of how many entries
belong there. Even putting all 244 outside edge leaves its raw KEV
share at least \(270/1815=14.9\%\), above both raw paper shares.

How much do the budgets depend on the reference? The lower
Wilson endpoints for disagreement imply 415 and 827 edits.
Five abstracts in the 200-paper panel differ after preprocessing,
four in the random sample. Restricting that sample to the 116
text-matched pairs lowers the endpoints to 397 and 818.
Only Qwen crosses its unrestricted threshold of 408. Changing
the reading instead of the text gives a different result: the
second pass yields budgets of 706 and 1,093, with lower endpoints
of 455 and 786. Both still exceed the corresponding thresholds.
The directional tests use the first-pass point budgets.

\begin{table}[t]
\centering\small\setlength{\tabcolsep}{4pt}
\begin{tabular*}{\linewidth}{@{\extracolsep{\fill}}lrrrrr@{}}
\toprule
& \multicolumn{2}{c}{Distribution, KEV} & Dist., P0 & \multicolumn{2}{c}{Edge share, KEV} \\
\cmidrule(lr){2-3}\cmidrule(lr){4-4}\cmidrule(lr){5-6}
\(\Gamma\) & reclass. & omitted & reclass. & reclass. & omitted \\
\midrule
1 & \jointKevReclOne & \jointKevOmitOne & \jointPzReclOne & \jointEdgeReclOne & \jointEdgeOmitOne \\
2 & \jointKevReclTwo & \jointKevOmitTwo & \jointPzReclTwo & \jointEdgeReclTwo & \jointEdgeOmitTwo \\
3 & \jointKevReclThree & \jointKevOmitThree & \jointPzReclThree & \jointEdgeReclThree & \jointEdgeOmitThree \\
5 & \jointKevReclFive & \jointKevOmitFive & \jointPzReclFive & \jointEdgeReclFive & \jointEdgeOmitFive \\
10 & \jointKevReclTen & \jointKevOmitTen & \jointPzReclTen & \jointEdgeReclTen & \jointEdgeOmitTen \\
\bottomrule
\end{tabular*}
\caption{Minimum Qwen label changes by bias ratio \(\Gamma\).
Distribution columns target the resampling reference; edge columns
target equality of shares. Project Zero (P0) retains observed support.}
\label{tab:joint}
\end{table}

Table~\ref{tab:joint} separates switching a label from adding a paper
originally outside the eight surfaces. An entry of \emph{none} means no
allocation of up to \jointOutside{} additions reaches the target.
Across both records, the continuous and integer checks agree in
\jointExactCells{} of \jointCells{} feasible distribution cases,
including \(\Gamma=1.5\) and excluding edge-only comparisons.

Can a mix of errors close the gap at lower cost? Count one edit per
paper switched, added or removed. Of the original \(n\) papers, at least
\(n-r-d\) keep their labels after \(r\) switches, \(d\) removals and
\(m\) additions. The two distributions therefore share mass at least
\((n-r-d)/\max(n,n-d+m)\). Their total variation distance is at most
\((r+d+m)/n\), the budget already allowed by the continuous switching
problem. For KEV at \(\Gamma=2\), even a mix of 407 edits for Qwen or
171 for Mistral falls short. Switching alone suffices at 408 and 172,
respectively. The appendix proves both thresholds without a solver.

An error count alone cannot predict the effect of corrections. Consider
the two allocations that reach the KEV reference at \(\Gamma=2\)
(Table~\ref{tab:mixed}). Both shift papers out of IoT, mobile and
industrial control. Under Qwen, enterprise software gains 182 papers,
more than any other surface. Under Mistral, its count stays fixed.
Enterprise software starts at 261 of 1,975 papers for Qwen and
647 of 2,504 for Mistral. Paired labels let us estimate how often
papers move between categories rather than assuming these
gap-closing transfers actually occur.

Project Zero has no observations in IoT or industrial control. Fixed-support
reweighting leaves those cells empty; it does not establish that the
underlying population has no mass there. In an exploratory check, we let
that group hold some latent mass and give the observed surfaces unrestricted
relative weights. Merging the surfaces into observed and unobserved groups
gives a lower bound on JSD. Matching the research proportions within each
group attains it. With the original model labels fixed, the smallest latent
share on the unobserved group that reaches the Project Zero resampling
reference is \pzMissingQwen{} under Qwen and \pzMissingMistral{} under
Mistral. These are break-even values, not estimates of omitted exploitation.

Does pooling venues conceal a different response to observation bias?
In an exploratory check, we subtract the three remaining venues' surface
counts from the full snapshot to isolate USENIX Security. With labels
fixed and \(\Gamma=2\), minimum divergence from KEV is 0.070 bits for
the 703 Qwen surface papers there and 0.063 for the other 1,272.
Mistral gives 0.026 and 0.017 bits (893 and 1,611 papers).
In both groups, changing classifiers moves the bound more than
switching groups does under either classifier.

\section{RQ3: Research-Claimed CVEs in KEV}
\label{sec:cve}

The surface comparison depends on the classifier. Matching CVEs
by identifier lets us compare research claims with KEV directly.
Research-claimed CVEs appear in KEV less often than other CVEs
of the same year. When we restrict all matching schemes to the
same population, only \ctlObserved{} events remain and every interval
includes parity.

\begin{table}[t]
\centering\small\setlength{\tabcolsep}{3pt}
\begin{tabular*}{\linewidth}{@{\extracolsep{\fill}}lrrrrr@{}}
\toprule
& \multicolumn{3}{c}{Own matches} & \multicolumn{2}{c}{Common support} \\
\cmidrule(lr){2-4}\cmidrule(lr){5-6}
Stratum & $n$ & $O/E$ & 95\% CI & $O/E$ & 95\% CI \\
\midrule
Year            & \nYear          & \oeYear          & \oeYearLow--\oeYearHigh & \csYear & \csYearLow--\csYearHigh \\
Year, comp.     & \nPartYear      & \oePartYear      & \oePartYearLow--\oePartYearHigh & \csPartYear & \csPartYearLow--\csPartYearHigh \\
Vendor          & \nVendor        & \oeVendor        & \oeVendorLow--\oeVendorHigh & \csVendor & \csVendorLow--\csVendorHigh \\
Vendor, year    & \nVendorYear    & \oeVendorYear    & \oeVendorYearLow--\oeVendorYearHigh & \csVendorYear & \csVendorYearLow--\csVendorYearHigh \\
Vendor, product & \nVendorProduct & \oeVendorProduct & \oeVendorProductLow--\oeVendorProductHigh & \csVendorProduct & \csVendorProductLow--\csVendorProductHigh \\
\bottomrule
\end{tabular*}
\caption{Observed ($O=\ctlObserved$) versus expected ($E$) KEV entries.
Common support fixes the same \csN{} vulnerabilities across rows.
Intervals divide exact Poisson limits for $O$ by $E$.}
\label{tab:control}
\end{table}

Papers published in 2020--2024 claimed \acadCves{} CVEs. Of the \acadInKev{} in
KEV, two carry 2019 identifiers. Table~\ref{tab:control} therefore matches
by identifier year rather than publication year whenever it uses time.

Against CVEs
of the same year, research CVEs reach KEV at \oeYear{} times the expected rate, and at
\oePartYear{} against the same year and component type; both intervals exclude one.
Matched on vendor, every interval includes one. The rows are not comparable, however,
because each scheme drops the research CVEs it cannot match, and it drops different
ones. Of the \ctlMatchAll{} research-claimed CVEs, only \ctlMatchVendorYear{} have
another NVD CVE from the same vendor and year, and \ctlMatchVendorProduct{} one from
the same product. On the \csN{} CVEs that every scheme can match (right columns), no
interval excludes one, the year-level one included.

The change from \oeYear{} to \csYear{} for the year-level comparison
isolates the restriction to common support: the matching rule is the
same in both cells. Within the right-hand panel, moving from year to
vendor and product keeps the three observed events fixed but changes
the expected count. The first comparison is about which research CVEs
can enter the analysis; the second is about which reference rates apply
to those CVEs. Comparing two rows on their own support mixes the two.

The product-level comparison on common support estimates an observed-to-expected
ratio of \csVendorProduct{}, with a conditional interval from
\csVendorProductLow{} to \csVendorProductHigh{}. With \ctlObserved{} events, this
comparison is compatible with both a lower and a higher rate than among other
vulnerabilities of the same vendor and product. The year-level deficit on its
broader population therefore does not establish a within-product deficit.
The data leave open whether researchers study different products or
find different vulnerabilities in the same products.

\section{RQ4: Public Code and CVEs by Vendor}
\label{sec:vendors}

The vendor analysis tests whether public-code references and KEV share have
different associations with research-claimed CVEs. We specified the
comparison of standardized rate ratios before fitting and chose the
formal contrast test afterward.

\begin{table}[t]
\centering\small\setlength{\tabcolsep}{4pt}
\begin{tabular*}{\linewidth}{@{\extracolsep{\fill}}lrr@{}}
\toprule
Predictor (standardized) & Rate ratio & 95\% CI \\
\midrule
Public-source reference share & \irrSrc & \irrSrcLow--\irrSrcHigh \\
Hardware share      & \irrHw  & \irrHwLow--\irrHwHigh \\
KEV share           & \irrKev & \irrKevLow--\irrKevHigh \\
\bottomrule
\end{tabular*}
\caption{Pre-registered negative-binomial model of research-claimed CVEs per vendor
(\rqVendors{} vendors, \rqResearch{} research CVEs; exposure: vendor CVEs).}
\label{tab:rq2}
\end{table}

\begin{table}[t]
\centering\small\setlength{\tabcolsep}{3.5pt}
\begin{tabular*}{\linewidth}{@{\extracolsep{\fill}}lrrrrr@{}}
\toprule
Vendor & CVEs & KEV & Claimed & Per 1k & Source \\
\midrule
\multicolumn{6}{@{}l}{\textbf{A.} Most KEV entries below the overall claim rate} \\
Microsoft & 12,043 & 334 & 66 & 5.5 & 0.6\% \\
Cisco & 6,330 & 77 & 15 & 2.4 & 0.9\% \\
Oracle & 8,242 & 39 & 25 & 3.0 & 0.5\% \\
Apache & 2,384 & 35 & 6 & 2.5 & 8.3\% \\
VMware & 765 & 27 & 1 & 1.3 & 2.2\% \\
Ivanti & 399 & 26 & 0 & 0.0 & 1.5\% \\
Citrix & 338 & 18 & 0 & 0.0 & 2.4\% \\
Fortinet & 937 & 17 & 1 & 1.1 & 1.1\% \\
Atlassian & 445 & 13 & 1 & 2.2 & 2.0\% \\
SonicWall & 176 & 13 & 0 & 0.0 & 3.4\% \\
\midrule
\multicolumn{6}{@{}l}{\textbf{B.} Most claimed CVEs among vendors absent from KEV} \\
LibTIFF & 241 & 0 & 31 & 128.6 & 41.1\% \\
QEMU & 398 & 0 & 21 & 52.8 & 10.3\% \\
Linux Found. & 341 & 0 & 15 & 44.0 & 50.4\% \\
SQLite & 50 & 0 & 15 & 300.0 & 36.0\% \\
Zephyr & 103 & 0 & 15 & 145.6 & 99.0\% \\
ONF & 55 & 0 & 13 & 236.4 & 5.5\% \\
\bottomrule
\end{tabular*}
\caption{KEV entries and research claims by NVD vendor (2002--2024 CVEs). Claims count CVEs reported by top-four papers in 2020--2024, in total and per 1,000 vendor CVEs. Source is the share of vendor CVEs linking to public code.}
\label{tab:vendors}
\end{table}

Holding CVE exposure and the other predictors fixed, a one-standard-deviation increase
in public-source reference share corresponds to \irrSrc{} times as many
expected research-claimed CVEs (Table~\ref{tab:rq2}). For KEV share,
the interval includes one (\irrKev{}, \irrKevLow{}--\irrKevHigh{}) but falls
below one among vendors with at least 50 CVEs
(\irrKevBig{}, \irrKevBigLow{}--\irrKevBigHigh{}).
The individual intervals do not test whether the coefficients differ.
We therefore compare them directly:
the ratio of the two rate ratios is \contrastConf{}
(\contrastConfLow{}--\contrastConfHigh{}, \(p\contrastConfP{}\)). The source effect
holds when we drop the five most-studied vendors and under Poisson errors with robust
variance; with a 50-CVE threshold it weakens (\(p = \irrSrcBigP{}\)). The proxy counts
references to code hosts and commits, which can point to a patch or a proof of concept
rather than to the product's source, so we call it a public-source reference share.
In an exploratory specification with an intercept-only zero-inflation component,
\revTwoZinbZeros{} of \revTwoZinbVendors{} vendors have no claimed CVEs, and the
contrast in the count component is \revTwoZinbContrast{}
(\revTwoZinbContrastLow{}--\revTwoZinbContrastHigh{}).
The public-code proxy may reflect how NVD curates references.
Before collecting Debian data, we specified an exploratory check
using the share of each vendor's CVEs that Debian maintainers map
to source packages independently of NVD references. Over \gfiveVendors{} vendors the
two proxies agree only weakly (Spearman \(\rho = \gfiveSpearman{}\)), yet the Debian
proxy gives a similar estimated rate ratio (\gfiveIrr{}, \gfiveIrrLow{}--\gfiveIrrHigh{}); all six
edge vendors of \S\ref{sec:case} score at most \gfiveEdgeMaxDebian{} on it.

Does the contrast persist when we count papers instead of CVEs?
We counted top-four papers naming each of \mentionsVendors{} vendors
in the title or abstract. Most vendors have zero mentions.
The negative-binomial fit failed to converge, so we used the
registered alternative, \mentionsFamily{}. The rate ratios are
\mentionsSrc{} (\mentionsSrcLow{}--\mentionsSrcHigh{}) for public-code
references and \mentionsKev{} (\mentionsKevLow{}--\mentionsKevHigh{})
for KEV share. Their ratio is \mentionsContrast{}
(\mentionsContrastLow{}--\mentionsContrastHigh{}), falling to
\mentionsDropContrast{} (\mentionsDropContrastLow{}--\mentionsDropContrastHigh{})
after excluding the five most frequently named vendors. Both
intervals include one. The evidence separating these predictors
therefore depends on counting research claims.

Two exploratory controls preserve the contrast for CVE claims:
with the vendor's mean CVSS score the ratio is \explorCvssContrast{}
(\explorCvssContrastLow{}--\explorCvssContrastHigh{}), and severity itself predicts
research-claimed CVEs (\explorCvssIrr{}, \explorCvssIrrLow{}--\explorCvssIrrHigh{});
with the number of distinct NVD products, \explorProductsContrast{}
(\explorProductsContrastLow{}--\explorProductsContrastHigh{}).

The hardware result runs counter to our registered prediction.
A one-standard-deviation increase in hardware share corresponds
to a rate ratio of \irrHw{} (\irrHwLow{}--\irrHwHigh{}) for
research-claimed CVEs. The predictor records whether a vulnerable
configuration requires hardware. It groups consumer devices and
enterprise appliances together, even though a researcher may
face different conditions for obtaining each. The six-vendor
audit in \S\ref{sec:case} examines those conditions directly.

A paper that reports a CVE may
add GitHub or commit references to that CVE's NVD entry, so source share could be
partly caused by the attention it is meant to explain. Two exploratory checks, outside
the registration, address that path. Computing both proxies only from CVEs that no
paper claimed leaves the source effect at \revASrc{} (\revASrcLow{}--\revASrcHigh{}),
so the association does not come from research CVEs themselves. Computing them only
from such CVEs with identifiers from 2018 or earlier, before the papers whose CVEs form
the outcome, leaves \revBVendors{} vendors and a source effect of \revBSrc{}
(\revBSrcLow{}--\revBSrcHigh{}, \(p=\revBSrcP{}\)). Part of that drop is the smaller
population: on the same \revBVendors{} vendors the first proxy gives \commonASrc{}
(\commonASrcLow{}--\commonASrcHigh{}), and the contrast between source and
exploitation survives (ratio \contrastB{}, \contrastBLow{}--\contrastBHigh{}). The
pre-period proxy does not establish temporal order: NVD adds references to old
records, and our feeds are a 2026 snapshot, so a reference on a 2015 CVE may date from
2023. The Debian proxy above does not read NVD's references, but it too is a current
snapshot; reconstructing references as of 2018 from NVD's change history is the next
test. Until then we read the result as an association.

The two groups in Table~\ref{tab:vendors} have nearly equal numbers of
research claims but different denominators. Panel~A selects the ten
vendors with the most KEV entries among those below the overall rate of
\mapOverallRate{} claims per 1,000 CVEs. Papers claim \mapPanelAResearch{}
of their \mapPanelACves{} CVEs. Panel~B selects the six vendors with the
most claims among those absent from KEV. Papers claim \mapPanelBResearch{}
of just \mapPanelBCves{} CVEs. Public-code references appear in
\mapPanelASource{} of CVEs in A and \mapPanelBSource{} in B.

The distinction between studying a product and claiming a vulnerability
matters most for Ivanti, Citrix and SonicWall. Together they account for
\mapZeroKev{} of the \mapPanelAKev{} KEV entries in panel~A, yet none of
their CVEs appears as a research claim. To see what a count of claims
misses, we turn to the products named in titles and abstracts.

\section{Case Study: Access to Edge Appliances}
\label{sec:case}

\begin{table}[t]
\centering\small\setlength{\tabcolsep}{4pt}
\begin{tabular*}{\linewidth}{@{\extracolsep{\fill}}lrrrr@{}}
\toprule
Vendor & KEV & Ransom. & Top-4 & Replication \\
\midrule
\caseRows
\bottomrule
\end{tabular*}
\caption{Matches by vendor or product in the full KEV catalog and in paper
titles or abstracts (\topFourPapers{} top-four and \repPapers{} replication papers).
Ransom.: matches that KEV marks as used in ransomware.}
\label{tab:case}
\end{table}

Aggregate shares do not show how often research mentions specific products.
Before counting, we fixed six vendors of virtual private network (VPN) gateways, firewalls and application
delivery controllers (Table~\ref{tab:case}). Together they hold \caseKev{} KEV entries,
\caseRansom{} of them marked as used in ransomware campaigns. Of \topFourPapers{}
top-four papers, \casePapersTopFour{} name any of them in title or abstract; of the
\repPapers{} replication papers, \casePapersRep{}. Neither top-four paper studies these
appliances: one finds protocol-level evasions in web application firewalls and lists
a Fortinet product among the affected providers, and the other names Palo Alto
Networks as an evaluation partner for a fraud classifier.

The search measures explicit mentions. A study can evaluate a product
without naming it in the abstract, and a study of a generic protocol
can apply to several vendors. Conversely, the two matches show how a
product can appear in an abstract without being the object of study.
The counts therefore identify papers for inspection rather than
estimate the share of research devoted to these appliances.

\begin{table*}[t]
\centering\small\setlength{\tabcolsep}{4pt}
\renewcommand{\arraystretch}{1.12}
\begin{tabular}{@{}>{\raggedright\arraybackslash}p{2.45cm}*{5}{>{\raggedright\arraybackslash}p{2.78cm}}@{}}
\toprule
& \multicolumn{2}{c}{Documented evaluation route} & \multicolumn{2}{c}{Documented restrictions} & \\
\cmidrule(lr){2-3}\cmidrule(lr){4-5}
Vendor & Access & Limits & Reverse engineering & Disclosure & Older releases \\
\midrule
\accessRows
\bottomrule
\end{tabular}
\caption{Evaluation and benchmark disclosure terms by vendor. Superscripts refer to the appendix.}
\label{tab:access}
\end{table*}

\finding{3}{Four vendors document evaluation images without purchase.
Three explicitly restrict benchmark disclosure; the fourth treats
nonpublic performance results as confidential.}

Table~\ref{tab:access} separates three decisions a research team faces:
which version it can obtain, which tests it can run and which results
it can publish. Fortinet offers a permanent but capped evaluation,
Citrix a free tier or trial, Palo Alto Networks and SonicWall time-limited
trials, and Cisco a demonstration mode inside a modeling lab. Ivanti
routes trial requests through sales. We count documented image offers,
separating the lab and sales routes from the four offers. Obtaining
a particular release still depends on eligibility and version.

A current image may differ from the version named in an exploitation
record. Fortinet documents a contract requirement for upgrades, Citrix
for downloads and Palo Alto Networks for installation. SonicWall ties
firmware support to an active contract. For Cisco the only evidence on
older releases comes from a forum; for Ivanti the policy remains unresolved.

All six licenses restrict reverse engineering, subject to applicable
exceptions. Fortinet and Palo Alto Networks restrict disclosure of
benchmark results. SonicWall requires written consent to share them
(clause 7.20). Citrix addresses competitive use separately from
confidentiality: clauses 1.8 and 6.1 cover nonpublic performance
results, with exclusions in 6.2. Ivanti requires prior written consent
for comparative analysis intended for publication (clause 4(n)).

\section{Choosing What to Evaluate}
\label{sec:implications}

The edge gap against KEV identifies a candidate for further study.
Testing an intervention requires a separate outcome. Public-code
references show a clearer contrast with KEV share for research-claimed
CVEs than for vendor mentions. Only \ctlObserved{} research findings appear
in KEV, too few to use that overlap to judge an intervention.

Sekar proposes building infrastructure that makes understudied systems
easier to evaluate~\cite{sekar2026streetlight}. The six-vendor access audit
identifies conditions for testing that proposal: documented access to
historical versions, usable evaluation environments and permission to
publish comparative results. A follow-up could compare participation and
publication outcomes before and after a vendor changes one of these
conditions, using a comparison group and a predeclared observation window.

For a comparative study, start with the three vendors offering images
whose terms explicitly restrict benchmark disclosure. Their rows in
Table~\ref{tab:case} account for \accessDirectKev{} of \caseKev{} KEV matches
and \accessDirectRansom{} of \caseRansom{} marked for ransomware use.
Including Citrix under the broader confidentiality criterion raises
those counts to \accessBroadKev{} and \accessBroadRansom{}. These are
vendor matches, not determinations of license coverage. Cisco's
general terms illustrate the distinction: we found no benchmark
clause, but silence alone does not establish permission.

Consumer firmware illustrates why access and execution need
separate measures. Studies of Mirai~\cite{antonakakis2017understanding}
and home deployments~\cite{alrawi2019security} document exploitation
and device security, respectively. Researchers can collect and
inspect images at scale~\cite{costin2014large}, yet Firmadyne~\cite{chen2016automated}
ran only 183 of the 1,124 router and IP-camera images that
Kim et al.\ collected~\cite{kim2020firmae}. Approaches to rehosting
firmware~\cite{fasano2021enabling} include hybrid execution~\cite{zaddach2014avatar},
microcontroller models~\cite{feng2020p,clements2020halucinator,scharnowski2022fuzzware}
and running individual services~\cite{tay2023greenhouse}.

A gateway archive could track which affected versions researchers
can obtain, run and compare publicly. Counting each stage against
the same set of versions would distinguish a missing image from
an execution failure or a restriction on publishing results. Browser
and mobile reward programs offer precedents for inviting external
research~\cite{finifter2013empirical,akgul2023bug}.

A team choosing between a gateway testbed and one that also
supports enterprise servers faces a different comparison in each
case. Pooling the two surfaces absorbs all 33 transfers from edge
to enterprise when we remove vendor matches. The other 73
transfers still reduce the combined count from 719 to 646.
The KEV share falls from 45.8\% to 42.6\%, a change of
3.2 percentage points, half the change for gateways alone.

Pooling also changes which measurement decision matters most.
Qwen assigns 380 of 1,975 papers (19.2\%) to the combined group
and Mistral assigns 809 of 2,504 (32.3\%). The models differ by
less than half a percentage point on gateways alone but by
13.1 points on the broader scope. Both estimates still fall below
the narrower KEV rule and above Project Zero (29 of 400).

The gateway lists share 90 papers. Qwen alone selects 29 and
Mistral alone 72. In 84 of these 101 cases the other model assigns
no surface. Qwen also places \instLargestCell{} papers from Mistral's
enterprise list outside the eight surfaces.

We tested 14 gateway patterns in an exploratory search.
Titles matched 15 of the 90~papers both models
selected. Adding abstracts raised the overlap to 32 of 90 among
99 search results. Across five additional venues, titles matched
3 of 33 papers and including abstracts raised the overlap to 7 of
33 among 31 results. Adding search results to model consensus
would expand the main reading list by 67 papers to 157 and the
replication list by 24 to 57. These totals measure workload, not recall.

Could a preprint feed surface gateway work five months early?
We linked 2,369 papers to the 2024--2025 TopVenues cohort
by DBLP key. A match in arXiv cs.CR required a shared author
key and title token Jaccard similarity of at least 0.55.
Of the 734 papers with matches, 13 had multiple candidates.
Using the latest submission per paper, 379 of 2,369 had a match
at least 150 days before the conference month. Using the earliest
raised that count to 386. Under either choice, only one of 34
gateway papers both models selected met the cutoff. Taking the union
gave four of 71 (5.6\%). Weighting the remaining papers by
the union's venue-year mix gave 16.1--16.4\%, using the latest
or earliest match per paper. This retrospective contrast favors
checking proceedings alongside the feed.

To test which papers to review first, we returned to the random
calibration sample. Across nine categories, the models disagreed
on 18 of 120 papers. Inspecting those 18 found 14 of
26 Mistral differences from the author and four of 16 for Qwen,
versus 3.9 and 2.4 expected by uniform sampling. Only Mistral
exceeded its central 95\% range for random draws without
replacement (1--7 for Mistral, 0--5 for Qwen). On the same
author's blind reread the counts were 12 of 25 and six of 19.
The models agreed on 12 papers where both differed from the
author on first reading and 13 on rereading. Sample agreements
as well as conflicts to detect these shared discrepancies.

\section{Threats to Validity}
\label{sec:threats}

Detection and disclosure can miss the same systems in both
records, so agreement cannot establish an exploitation rate.
Published work reflects both project choice and venue selection.
Preprint matches can draw on metadata revised after submission.

The blind reread measures one author's consistency. Bootstrap
intervals condition on that author's judgments and frozen model
labels. The random sample missed industrial control, the source
of all unseen transfers in both fixed-catalog solutions. A
stratified audit could sample each predicted category and
weight it by its corpus share.

Vendor and product errors in NVD can change which CVEs enter
a matching stratum~\cite{dong2019detection}.
The public-code proxy misses repositories that NVD does not link,
and hardware classification depends on Common Platform Enumeration
(CPE) configurations. The access audit records terms as of
\accessConsulted{}, with disclosure clauses and Cisco's free lab
rechecked on \accessFollowup{}. Terms vary by release; a current
offer does not establish access when a team chose its project.

\section{Conclusion}
Both classifiers place the gateway share of published research
below KEV and above Project Zero. Removing vendor matches
narrows the calibrated Mistral gap against KEV from 7.0 to
0.6 percentage points. Our bounds show why the direction of
label changes matters. At twofold observation bias, both estimated
budgets suffice in size, yet neither reaches the KEV reference
using only transitions seen in the random sample. A team choosing
a testbed should first identify whose exposure the record captures
and then check which classification decisions drive the gap.

\appendix

\section*{Ethical Considerations}
The study combines public bibliographic and vulnerability records with
a prior study's released data. The author classified research targets.
A vendor may appear frequently in research because its products are easy
to study. Interpreting that count as a security ranking could penalize
access. The replay uses anonymized vendor counts for model fitting.
The appliance audit names vendors so readers can check the affected
products and the terms governing access and publication.

\section*{Open Science}
The replication workflow uses aggregate counts.
To run the analysis from \texttt{streetlight-aggregate.zip},
extract the archive and enter \texttt{artifact/}.
Open \texttt{index.html} locally to compare the eight surfaces and
export counts as CSV. With Python~3.14, \texttt{python quick.py}
checks the manifest and numerical certificates without extra packages.
For the full replay, install the pinned dependencies as described in
the README. Run \texttt{python reproduce.py} to recompute the results
offline and compare them with \texttt{expected.json}.

The replay starts from surface counts, joint label counts, matching
strata and anonymized vendor counts. The joint table in
\texttt{calibration.json} retains all 6,098 papers. Its 365 entries
in the Qwen outside row and Mistral enterprise column include both
invalid Qwen outputs. Subtract these two before comparing labels:
\instLargestCell{} entries remain in that cell and \instDisagreements{}
valid pairs disagree.

For calibration, sampling joint counts gives
the same distribution as resampling individual papers. The order of draws
differs, so the replay allows 0.005 bits per bootstrap interval endpoint.
For the 116 text-matched papers it checks the calculations conditional
on membership; verifying membership requires the original texts.

The replay also isolates the audited venue by subtracting counts
before normalizing each group. For the preprint comparison,
\texttt{windows.py} uses grouped lead times from the TopVenues
snapshot (\texttt{0f4dbaa9}) and arXiv cs.CR (\texttt{c11e4e1e}).
It computes coverage after linkage for both dates. Use
\mbox{\texttt{python review.py -{}-example}} to compare both readings
with random draws of 18 out of 120 papers.

For KEV at \(\Gamma=2\), the replay compares the minima returned by
Clarabel and SCS and checks whole-paper allocations. The mixed-edit
certificate below uses only the released shares and counts.

The underlying study uses the following snapshots (SHA-256 prefixes):
the \texttt{security-20-v6} corpus (\texttt{\shaCorpus}), KEV
version \kevVersion{} (\texttt{\shaKev}), the Project Zero
\texttt{All} export (\texttt{\shaProjectZero}) and the released list
of research-claimed CVEs (\texttt{\shaResearchCves}). The local
manifest also hashes each of the \nvdFeeds{} NVD JSON~2.0 feeds.
Local model outputs pair each label with its quoted evidence and
codebook hash (\texttt{\shaCodebook}). The primary Qwen and Mistral
files have prefixes \texttt{\shaLabelsQwen} and \texttt{\shaLabelsMistral}.
The archive includes the codebook, prompt template and decoding settings.
We omit third-party abstracts, model quotations and raw exports with
unresolved redistribution terms. Reconstructing the counts from individual
papers requires those inputs and a separate inference run.
The edge-rule check likewise uses the original records. To recover
its shares from aggregate counts, apply the transfers reported in
the calibration analysis to KEV and leave Project Zero unchanged.

The local registration for the vendor analysis (RQ4, originally filed
as RQ2) predates model fitting. A separate Lean~4 module checks
monotonicity of the cross-multiplied break-even condition in
\S\ref{sec:bias}, two edge instances, the zero-support lemma and
monotonicity of the pairwise admissibility constraint. The algebraic
step from fractions to integers is outside the formal check.

\section*{Sources for Table~\ref{tab:access}}
{\setlength{\itemsep}{0pt}\setlength{\parsep}{0pt}\accessSources}

\begin{table*}[t]
\centering
\begin{tabular*}{\linewidth}{@{\extracolsep{\fill}}lrrr>{\color{res}}rrrr>{\color{res}}rr@{}}
\toprule
& & \multicolumn{4}{c}{Qwen} & \multicolumn{4}{c}{Mistral}\\
\cmidrule(lr){3-6}\cmidrule(l){7-10}
Surface & KEV & Papers & \(10^6u\) & \(\Delta\) & \(100w\) & Papers & \(10^6u\) & \(\Delta\) & \(100w\)\\
\midrule
Edge & 270 & 119 & 481980 & 147 & 100 & 162 & 464044 & 155 & 100 \\
IoT & 109 & 493 & 540920 & $-222$ & 200 & 417 & 534414 & $-79$ & 200 \\
Browser & 157 & 257 & 499420 & 0 & 155 & 268 & 499435 & 0 & 126 \\
OS & 331 & 337 & 490200 & 0 & 100 & 444 & 497867 & 0 & 100 \\
Mobile & 89 & 340 & 540920 & $-118$ & 200 & 338 & 534414 & $-62$ & 200 \\
Client & 156 & 75 & 481980 & 79 & 100 & 166 & 464044 & 17 & 100 \\
Enterprise & 449 & 261 & 481980 & 182 & 100 & 647 & 499435 & 0 & 107 \\
ICS & 10 & 93 & 540920 & $-68$ & 200 & 62 & 534414 & $-31$ & 200 \\
\bottomrule
\end{tabular*}
\caption{KEV at \(\Gamma=2\). Add \(\Delta\) to the paper counts, weight KEV by \(w\) and use \(u\) for the lower bound.}
\label{tab:mixed}
\end{table*}

\newpage
\section*{Checking the mixed-edit thresholds}
Table~\ref{tab:mixed} shows how 408 Qwen edits or 172 Mistral edits
reach the KEV reference. For example, Qwen's edge count rises
from 119 to 266. Let \(A\) and \(P\) be the paper shares before and
after the edits. Normalize the KEV counts weighted by \(w_i\in[1,2]\)
to obtain \(T(w)\). The ratios \(u_i\) rule out one fewer edit.

For any \(0<u_i<1\), set \(g_i=\frac12\log_2(2u_i)\) and
\(h_i=\frac12\log_2(2(1-u_i))\). The log-sum inequality applied to
\((P_i,T_i)\) and \((u_i,1-u_i)\) gives
\(\mathrm{JSD}(P,T)\ge g\cdot P+h\cdot T\) after summing over surfaces.
Moving one unit of mass reduces the first term by at most the
difference between its largest and smallest coefficients.

Since \(k\) edits move at most \(k/n\) mass, a lower bound is
\[
g\cdot A-\frac{k}{n}(\max g-\min g)
+\min_{w\in\{1,2\}^8}h\cdot T(w).
\]
The vertices suffice because the weighted average is monotone or
constant in each weight with the others fixed.

At 407 Qwen edits and 171 Mistral edits, the respective bounds
exceed 0.00164784 and 0.00162967 bits, both above the KEV
reference (0.00162912 bits, rounded). Summing the positive
\(\Delta\) entries gives 408 and 172 edits. With the listed weights,
these attain 0.00160623 and 0.00158994 bits, respectively.

\section*{Checking directional thresholds}
Number surfaces as in Table~\ref{tab:mixed}, with 9 for outside.
In Table~\ref{tab:flows}, Q and M denote Qwen and Mistral. Cases U
minimize unobserved edits with KEV fixed. Cases A use observed edits
only and minimize additions from unassigned KEV entries. In the two
feasible A solutions, all additions go to surface 8.

\begin{table}[h]
\centering\small
\begin{tabular*}{\linewidth}{@{\extracolsep{\fill}}lrrrr@{}}
\toprule
Transfer & Q-U & M-U & Q-A & M-A\\
\midrule
IoT to outside &340&238&360&249\\
Browser to enterprise &39&0&67&0\\
OS to outside &0&49&0&70\\
Mobile to OS &111&0&33&0\\
Mobile to outside &103&192&199&201\\
Enterprise to OS &0&149&0&138\\
Outside to enterprise &0&239&0&184\\
ICS to edge &46&27&0&0\\
ICS to client &20&0&0&0\\
\midrule
KEV additions &0&0&67&20\\
JSD (\(10^{-6}\) bits) &1491&1538&1621&1561\\
\bottomrule
\end{tabular*}
\caption{Feasible paper transfers and catalog additions at \(\Gamma=2\).}
\label{tab:flows}
\end{table}

Use KEV weights \((1,2,2,2,2,1,1,2)\) for Q-U. For M-U and M-A,
replace the sixth and seventh weights with \((1.302,2)\) and
\((1.384,2)\), respectively. For Q-A replace the seventh with 1.314.
Apply each column to the original counts before normalizing.

\begin{table*}[t]
\centering\small
\begin{tabular*}{\linewidth}{@{\extracolsep{\fill}}lrrrrrrrrrr@{}}
\toprule
& \multicolumn{9}{c}{GPT-5.4 classification from vendor and product names} & \\
\cmidrule(lr){2-10}
Rule & Edge & IoT & Browser & OS & Mobile & Client & Enterprise & Industrial & Other & Total\\
\midrule
Edge & \textbf{199}&7&0&0&0&2&42&0&20&270\\
IoT & 21&\textbf{65}&0&1&0&0&8&0&14&109\\
Browser & 0&0&\textbf{119}&3&6&0&1&0&28&157\\
OS & 0&0&0&\textbf{242}&0&2&24&0&63&331\\
Mobile & 4&0&0&2&\textbf{43}&0&2&0&38&89\\
Client & 0&0&35&17&0&\textbf{76}&27&0&1&156\\
Enterprise & 3&2&2&20&1&3&\textbf{395}&2&21&449\\
Industrial & 0&0&0&0&0&0&0&\textbf{8}&2&10\\
Other & 5&7&3&22&0&13&165&4&\textbf{25}&244\\
\midrule
Total & 232&81&159&307&50&96&664&14&212 & 1,815\\
\bottomrule
\end{tabular*}
\caption{KEV entries by product classification. Bold counts mark agreement. Other includes unassigned entries.}
\label{tab:products}
\end{table*}

Can one fewer edit or addition suffice? Let \(K\) be the total
edit budget and \(B\) the cap on unseen edits. With KEV fixed,
set \(B=65\) for Qwen and 26 for Mistral. With \(B=0\), allow
66 or 19 KEV additions, respectively.
Compute \(g,h\) as above using Table~\ref{tab:dual}. Minimize
\(h\cdot T\) by assigning the allowed additions to the smallest \(h_i\)
and checking the weight vertices. This works because every added
entry can receive weight two there and no entry can contribute a
smaller coefficient. Subtract the original KEV reference from this
minimum and add the difference to each \(g_j\) to obtain \(c_j\);
set \(c_9=0\).

Let \(n_i\) be the model counts, including \(n_9\) (4,123 or 3,594).
Let \(d_{ij}\) indicate a change and \(b_{ij}\) a change absent from
the model's random reference matrix. For nonnegative prices
\(\alpha,\beta\), compute
\[
\sum_i n_i\min_j(c_j+\alpha d_{ij}+\beta b_{ij})
-\alpha K-\beta B.
\]
Each paper can contribute no less than its row minimum after charging
for edits. Subtracting the maximum charges therefore bounds the final
surface count times (JSD minus the reference) from below. All four
values are positive, ruling out one fewer correction.

\newpage
\begin{table}[h]
\centering\small
\begin{tabular*}{\linewidth}{@{\extracolsep{\fill}}lrrrr@{}}
\toprule
& \multicolumn{2}{c}{Unseen edits} & \multicolumn{2}{c}{KEV additions}\\
\cmidrule(lr){2-3}\cmidrule(l){4-5}
Parameter & Q-U & M-U & Q-A & M-A\\
\midrule
\(10^6u_1\)&473791&459757&441752&437746\\
\(10^6u_2\)&509851&500515&521895&500569\\
\(10^6u_3\)&506674&510194&520717&525504\\
\(10^6u_4\)&500518&500519&500577&500569\\
\(10^6u_5\)&509852&500518&521895&500569\\
\(10^6u_6\)&473790&499387&463285&499439\\
\(10^6u_7\)&497393&500517&499447&500569\\
\(10^6u_8\)&673769&685520&521895&579444\\
\midrule
\(10^8\alpha\)&1332871&63&3009948&1696\\
\(10^8\beta\)&24067444&28816298&9016198&20227067\\
\midrule
\textcolor{res}{\textbf{Bound}} &\textbf{0.02134}&\textbf{0.07742}&\textbf{0.02055}&\textbf{0.02296}\\
\bottomrule
\end{tabular*}
\caption{Lower bounds for one fewer change than in Table~\ref{tab:flows}.
Each positive value in the last row rules out that reduction.}
\label{tab:dual}
\end{table}

The two tables bracket each minimum. In the Q-U column,
Table~\ref{tab:flows} reaches the target with 66 unseen edits.
Table~\ref{tab:dual} rules out 65: the lower bound is 0.02134,
above zero. The first eight rows give the scaled ratios in
the surface order of Table~\ref{tab:mixed}. The next two give the prices
for any edit (\(\alpha\)) and the additional cost of an unseen edit
(\(\beta\)). The replay bounds the logarithms with rational numbers
so the verdict does not depend on rounded divergences.

\newpage
\section*{Checking the product comparison}
Table~\ref{tab:products} separates two ways the edge count changes.
Read across the edge row: of 270 rule matches, 199 stay at the edge
and 42 move to enterprise software. Read down the edge column:
33 entries join the edge category, including 21 from IoT.
The net change of 38 hides 104 entries that switch sides.

Browser counts differ by just two, yet 38 entries leave and 40
enter. With all 1,815 entries in the denominator, the share rises.
Among classified entries it falls from 157/1,571 to 159/1,603.
The small reversal illustrates why an audit needs both the
transition counts and the population each procedure retains.
The artifact's \texttt{compare.py} reports both for paired labels.
For separate populations it compares shares without inferring
item-level transitions.

We sorted distinct pairs by hash, sent seven batches of 100 and
one of 62 to Azure GPT-5.4, and checked that each input received
one category. No rule labels or vulnerability descriptions entered
the prompt. The diagonal contains 1,172 of 1,815 entries including
the residual category. In a follow-up comparison restricting the
rules to the same two name fields, 1,119 entries agree. The
rules now assign 269 rather than 270 entries to the edge, yet
the edge share rises from 17.2\% to 18.6\% because the assigned
population falls from 1,571 to 1,445. Both procedures still
place 199 entries at the edge. Restricting the inputs changes
coverage more than the edge count.

Of the 244 entries outside the original eight categories, the
model assigns 165 to enterprise software and four to industrial
control. The latter count is smaller than either construction in
Table~\ref{tab:flows} (67 and 20). Those constructions show
what is mathematically possible when additions concentrate in
one category. The name-based assignments instead spread across
categories and also revise entries already classified.

\end{document}